\documentclass[a4paper,fleqn]{cas-sc}
\usepackage[numbers,sort&compress]{natbib}
\usepackage{amsmath,amssymb,booktabs,xcolor,multirow}
\usepackage{needspace}
\usepackage[no-math]{fontspec}
\makeatletter\@fleqnfalse\makeatother
\ExplSyntaxOn
\cs_set:Npn \__first_footerline: {}
\ExplSyntaxOff

\ExplSyntaxOn
\cs_new_eq:NN \__paper_original_printorcid: \printorcid
\RenewDocumentCommand \printorcid {} {
  \seq_if_empty:NF \g_stm_orcid_seq { \__paper_original_printorcid: }
}
\ExplSyntaxOff
\begin{document}
\let\WriteBookmarks\relax
\shorttitle{Singularity Analysis of Elastic and Piezoelectric V-Notches}
\shortauthors{P. Zhang et al.}
\title[mode=title]{Singularity Analysis of V-Notches in Elastic and Piezoelectric Solids Using Boundary-Integral-Based Machine Learning}
\author[1]{Peijun Zhang}
\cormark[1]
\ead{peijun.zhang@uni-siegen.de}

\author[2]{Yan Gu}
\cormark[1]
\ead{guyan@nbu.edu.cn}

\author[3]{Mei Yu}

\author[1,2]{Chuanzeng Zhang}
\cormark[1]
\ead{c.zhang@uni-siegen.de}

\affiliation[1]{organization={Department of Civil Engineering, University of Siegen},
  addressline={Paul-Bonatz-Str. 9--11},
  city={Siegen},
  postcode={57076},
  country={Germany}}
\affiliation[2]{organization={Faculty of Mechanical Engineering and Mechanics, Ningbo University},
  city={Ningbo},
  postcode={315211},
  country={China}}
\affiliation[3]{organization={Institute for Theoretical Physics, TU Dresden},
  city={Dresden},
  postcode={01062},
  country={Germany}}
\cortext[cor1]{Corresponding authors.}
\begin{abstract}
	A boundary-integral-based machine learning (BBML) formulation is
	developed to identify the near-tip eigenfields of two-dimensional
	V-notches in elastic and piezoelectric solids. Generalized notch-tip
	neural networks (GNTNNs) represent the dominant radial power laws
	with trainable singular exponents and use a neural closure for
	higher-order contributions. An inverse loading strategy adjusts the
	relative mechanical and electric loading components to obtain a
	response dominated by a selected eigensolution. The corresponding
	angular functions are reconstructed from near-tip interior fields
	computed by the boundary integral representation, using a
	shared-frequency regression model. Elastic benchmarks examine the
	effects of notch-opening angle, GNTNN region size, and finite plate
	geometry. Piezoelectric examples investigate coupled electroelastic
	modes in PZT-4 and PZT-5H under different notch angles and
	polarization directions. The identified exponents agree with
	reference eigenvalue solutions, and the reconstructed angular
	fields reproduce the reference results for the cases examined.
\end{abstract}

\maketitle

\section{Introduction}

Sharp V-notches can produce strongly localized stress fields and
are therefore relevant to the fracture assessment of notched
components~\cite{savruk2017stress,seweryn2002verification}.
A crack can be regarded as the limiting case of a V-notch with
zero opening angle~\cite{williams1952stress}.
For conventional straight-crack problems, the leading near-tip
stress singularity has a known square-root form, which provides
the basis for defining stress intensity factors (SIFs) and, in
piezoelectric materials, electric displacement intensity factors
(EDIFs)~\cite{gross2006fracture,suo1992fracture}.
For a V-notch, however, the singular exponents are generally not
known in advance. They depend on the local notch geometry,
material properties and orientation, and the conditions
prescribed on the notch faces~\cite{williams1952stress,
	cheng2015stress,yang2022singularity,
	yao2024piezoelectric_vnotches}.
Characterizing the near-tip field therefore requires both the
admissible singular exponents and their associated angular
functions.

Classical V-notch analysis determines these quantities through
a local eigenvalue problem. Williams' eigenfunction expansion
established the characteristic equations for isotropic elastic
notches~\cite{williams1952stress}. Subsequent analytical and
numerical studies have addressed orthotropic and bimaterial
notches, as well as finite notched
components~\cite{gross1972plane,wu2008analytical,
	li2008method,pageau1995finite}.
Finite-element approaches include hybrid elements incorporating
computed wedge-tip eigensolutions, XFEM enrichment for notch
intensity factors, and characteristic analysis coupled to
conventional finite elements~\cite{chen2001novel,yi2017sifs,
	yao2018notch_fem}.

Boundary-element analyses have likewise combined local
asymptotic expansions or characteristic equations with the
boundary formulation. Singular boundary elements have also
been developed to represent notch-tip fields and evaluate
notch intensity factors~\cite{niu2008vnotch_bem,
	cheng2009evaluation,niu2009new,cheng2013analysis,
	han2019determination,li2019extended_vnotch_bem,
	hu2023fast_multipole_vnotch,huang2024stress}.
These methods provide accurate near-tip solutions, but their
local singular representation generally relies on a
characteristic analysis or a prescribed asymptotic structure.

The analysis becomes more involved for piezoelectric V-notches
because the mechanical and electric fields are coupled. A
piezoelectric eigensolution can contain displacement, stress,
electric potential, and electric displacement components.
Xu and Rajapakse~\cite{xu2000singularities} derived
characteristic equations for piezoelectric wedges and junctions
using complex potentials and eigenfunction expansions.
Related studies have examined piezoelectric multi-wedges and
the effects of material gradation, notch angle, polarization
direction, and boundary conditions on electroelastic
singularities~\cite{hwu2008electromechanical,
	yang2022singularity,yao2024piezoelectric_vnotches}.
Hybrid singular elements, finite-element eigenanalysis,
scaled-boundary finite elements, and asymptotic reconstruction
from finite-element results have also been applied to
piezoelectric notch fields~\cite{ping2008piezo_notch_fem,
	sze2001edge_singularities,li2013piezo_notches_sbfem,
	pan2024piezo_notch_fem}.
The resulting eigensolutions are coupled electroelastic modes
rather than purely mechanical opening or shear modes.

For fixed local notch geometry, material properties,
orientation, and notch-face conditions, the singular exponents
and normalized angular functions are properties of the local
asymptotic problem. External loading changes the amplitudes
with which these eigensolutions appear in the near-tip field.
Under general loading, several modes may contribute
simultaneously. Over a finite sampling region, their radial
power-law terms can be difficult to separate, making the
identification of individual exponents poorly conditioned.
Controlling the relative excitation of these modes can
therefore help identify their exponents from computed fields.

Physics-informed neural networks (PINNs) represent physical
fields while incorporating governing equations and boundary
conditions into training~\cite{raissi2019PINN,
	karniadakis2021PINN}. In fracture mechanics, PINNs and
energy-based variants have been combined with phase-field
models for brittle crack growth~\cite{goswami2020PINN_FM,
	ghaffari2023phasefield_pinn,lian2023phasefield_pinn}.
For explicitly represented cracks, near-tip enrichment,
interface treatments, discontinuity embeddings, and
complex-potential formulations have been
investigated~\cite{gu2023PINN_FM,gu2024PINN_FM,
	zhao2025PINN_FM,zhou2026km_pinn}.
Related studies have estimated SIFs and T-stress and modeled
fatigue crack propagation~\cite{guo2025lefm_pinn,
	chen2024fatigue_pinn}. For elastic V-notches, Yu
et al.~\cite{yu2024vnotch_pinn} combined locally adaptive
sampling with observational data to calculate notch stress
intensity factors.

Boundary-integral-based neural network methods take another
route: unknown boundary quantities are represented by neural
networks (NNs), and boundary integral equation (BIE)
residuals are used for training~\cite{sun2023binn,
	zhang2024boundary}. This formulation reduces the dimension
of the training region and avoids evaluating governing-equation
residuals throughout the domain. A boundary-integral-based
machine learning (BBML) formulation has also been developed
for elastic and piezoelectric cracks~\cite{zhang2026novel,zhang2026piezoelectriccracks}.
For V-notches, the leading exponent cannot generally be
prescribed as the square-root term used for cracks. The
present problem is therefore to identify the exponent and
its associated angular field while resolving the contributions
of multiple admissible modes.

This study develops a BBML approach for identifying the
near-tip eigenfields of elastic and piezoelectric V-notches
without supplying their singular exponents to the boundary
representation. Generalized notch-tip neural networks
(GNTNNs) represent the dominant radial power laws and treat
their exponents as trainable parameters. To reduce interference
from other eigensolutions, the relative components of the
applied mechanical and electric loading are optimized together
with the GNTNN parameters. The optimized loading is used to
obtain a near-tip response dominated by a selected mode.
After identifying its exponent, the corresponding angular
field distributions are reconstructed from computed internal
fields without prescribing analytical angular eigenfunctions
in the learning model.

The approach is first assessed using isotropic elastic
V-notches, for which analytical exponents and angular
functions provide reference solutions. The effects of the
GNTNN region size and finite plate geometry on exponent
identification are also examined. The method is then applied
to V-notches in PZT-4 and PZT-5H to investigate the effects
of notch-opening angle and polarization direction on the
identified electroelastic modes and the loading combinations
used to isolate them.

\section{Boundary integral formulation and V-notch eigenfields}
\label{sec:background}
The elastic and piezoelectric calculations use the same boundary-integral representation. For a piezoelectric solid without body forces or free volume charge, the equilibrium and Gauss equations are $\sigma_{ij,j}=0$ and $D_{i,i}=0$. The strain and electric field are $\varepsilon_{ij}=(u_{i,j}+u_{j,i})/2$ and $E_i=-\phi_{,i}$. The elastic limit follows by removing the electric variables and coupling coefficients. For other polarization directions, the material coefficients are transformed to the global coordinate system.
For a transversely isotropic piezoelectric material under plane strain, with the $x_2$ axis aligned with the polarization direction, the constitutive law is
\begin{equation}
	\begin{bmatrix}
		\sigma_x \\
		\sigma_y \\
		\tau_{xy} \\
		D_x \\
		D_y
	\end{bmatrix}
	=
	\begin{bmatrix}
		c_{11} & c_{13} & 0 & 0 & -e_{31} \\
		c_{13} & c_{33} & 0 & 0 & -e_{33} \\
		0 & 0 & c_{44} & -e_{15} & 0 \\
		0 & 0 & e_{15} & \kappa_{11} & 0 \\
		e_{31} & e_{33} & 0 & 0 & \kappa_{33}
	\end{bmatrix}
	\begin{bmatrix}
		\varepsilon_x \\
		\varepsilon_y \\
		\gamma_{xy} \\
		E_x \\
		E_y
	\end{bmatrix},
	\label{eq:piezo_matrix}
\end{equation}

\subsection{Generalized boundary integral representation}
\label{subsec:BIE_piezo}

Let $\Gamma_u$ and $\Gamma_t$ denote the parts of the boundary on
which mechanical displacement and traction are prescribed,
respectively. The electrical boundary is partitioned independently
into $\Gamma_\phi$, with prescribed potential, and $\Gamma_D$, with
prescribed normal electric displacement. With $\mathbf n$ denoting
the outward unit normal, these data are written as
\begin{equation}
	\begin{aligned}
		u_i&=\bar u_i &&\text{on }\Gamma_u,
		&\qquad \sigma_{ij}n_j&=\bar t_i &&\text{on }\Gamma_t,\\
		\phi&=\bar\phi &&\text{on }\Gamma_\phi,
		&\qquad D_i n_i&=\bar D_n &&\text{on }\Gamma_D,
	\end{aligned}
	\label{eq:piezo_boundary_data}
\end{equation}
where $i=1,2$,
$\Gamma=\Gamma_u\cup\Gamma_t=\Gamma_\phi\cup\Gamma_D$,
$t_i=\sigma_{ij}n_j$, and $D_n=D_i n_i$.

The generalized displacement and traction vectors are defined as
\begin{equation}
	\mathbf{u}=
	\begin{bmatrix}
		u_1\\
		u_2\\
		-\phi
	\end{bmatrix},
	\qquad
	\mathbf{t}=
	\begin{bmatrix}
		t_1\\
		t_2\\
		D_n
	\end{bmatrix}.
	\label{eq:generalized_up_piezo}
\end{equation}

At a boundary collocation point $\boldsymbol\xi$, the generalized
displacement boundary integral equation (DBIE) takes the
form~\cite{haojiang1998boundary}
\begin{equation}
	c_{IJ}(\boldsymbol{\xi})u_J(\boldsymbol{\xi})
	+
	\operatorname{p.v.}
	\int_{\Gamma}
	t_{IJ}^{\ast}(\mathbf{x},\boldsymbol{\xi})
	u_J(\mathbf{x})
	\,\mathrm{d}\Gamma(\mathbf{x})
	=
	\int_{\Gamma}
	u_{IJ}^{\ast}(\mathbf{x},\boldsymbol{\xi})
	t_J(\mathbf{x})
	\,\mathrm{d}\Gamma(\mathbf{x}).
	\label{eq:DBIE_piezo}
\end{equation}
Here, $\boldsymbol\xi$ is the source point at which the DBIE is
enforced, whereas $\mathbf{x}$ is the field point that varies along
the boundary during integration. The indices $I,J$ range from
$1$ to $3$ for piezoelectric problems and from $1$ to $2$ for
purely elastic problems. The kernels $u_{IJ}^{\ast}$ and
$t_{IJ}^{\ast}$ are the generalized displacement and traction
fundamental solutions, respectively. At a smooth boundary point,
$c_{IJ}(\boldsymbol\xi)=\delta_{IJ}/2$. The integral containing
$t_{IJ}^{\ast}$ is understood in the Cauchy principal-value sense
when the source point lies on the integration boundary.

Equation~\eqref{eq:DBIE_piezo} relates the generalized displacement
and traction over the boundary. For each prescribed boundary
condition, the known quantity is assigned directly, while the
corresponding unknown quantity is represented by an NN. Substituting
these boundary fields into Eq.~\eqref{eq:DBIE_piezo} at the selected
collocation points produces the residuals used to train the NN.
When the notched plate is divided into subdomains, a DBIE is
enforced for each subdomain, together with displacement continuity
and traction equilibrium across their common interface.

The fundamental solutions used for the isotropic elastic examples
and the explicit componentwise solutions used for the
transversely isotropic piezoelectric examples are provided in
Appendices~\ref{app:elastic_dbie_fundamental} and
\ref{app:piezo_dbie_fundamental}, respectively.

\subsection{Elastic V-notch eigenfields}
\label{subsec:vnotch_elastic}
\begin{figure}[pos=htbp]
	\centering
	\includegraphics[scale=0.9]{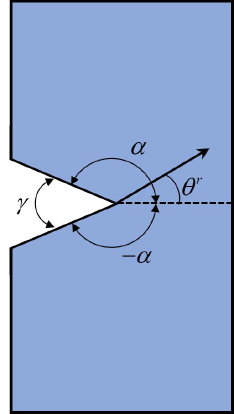}
	\caption{Schematic illustration of a traction-free V-notch and the associated near-tip polar coordinate system.}
	\label{fig:CPT2_V}
\end{figure}

A traction-free V-notch and its local polar coordinates are shown in Fig.~\ref{fig:CPT2_V}. The material sector and its relation to the notch-opening angle $\gamma$ are
\begin{equation}
	-\alpha \leq \theta^r \leq \alpha,
	\qquad
	\alpha=\pi-\frac{\gamma}{2},
	\label{eq:vnotch_sector}
\end{equation}
For isotropic elasticity, an Airy stress function of the form $r^{\lambda+1}F(\theta^r)$ yields symmetric and antisymmetric Williams branches~\cite{williams1952stress,li2008method}. Their respective angular functions are
\begin{equation}
	F_{\mathrm I}(\theta^r)
	=
	b\cos[(\lambda+1)\theta^r]
	+
	d\cos[(\lambda-1)\theta^r].
	\label{eq:vnotch_F_opening_general}
\end{equation}
\begin{equation}
	F_{\mathrm{II}}(\theta^r)
	=
	a\sin[(\lambda+1)\theta^r]
	+
	c\sin[(\lambda-1)\theta^r].
	\label{eq:vnotch_F_shear_general}
\end{equation}
Imposing traction-free conditions on $\theta^r=\pm\alpha$ gives the respective characteristic equations
\begin{equation}
	\sin(2\lambda\alpha)
	+
	\lambda\sin(2\alpha)
	=
	0.
	\label{eq:vnotch_symmetric}
\end{equation}
\begin{equation}
	\sin(2\lambda\alpha)
	-
	\lambda\sin(2\alpha)
	=
	0.
	\label{eq:vnotch_antisymmetric}
\end{equation}
Roots with $0<\lambda<1$ give singular stresses proportional to $r^{\lambda-1}$, while their nonrigid displacement terms vary as $r^{\lambda}$. The associated angular functions follow from the null vectors of the notch-face systems. These characteristic equations provide reference exponents for validating the BBML results; their roots are not supplied to the GNTNNs during training.

\subsection{Piezoelectric V-notch eigenfields}
\label{subsec:vnotch_piezo}
Piezoelectric notch-face conditions couple the mechanical and electric singular fields. The reduced compliance representation used for the characteristic problem is~\cite{xu2000singularities}
\begin{equation}
	\begin{bmatrix}
		\varepsilon_{xx}\\
		\varepsilon_{yy}\\
		\gamma_{xy}\\
		E_x\\
		E_y
	\end{bmatrix}
	=
	\begin{bmatrix}
		a_{11} & a_{12} & a_{13} & b_{11} & b_{21}\\
		a_{12} & a_{22} & a_{23} & b_{12} & b_{22}\\
		a_{13} & a_{23} & a_{33} & b_{13} & b_{23}\\
		-b_{11} & -b_{12} & -b_{13} & d_{11} & d_{12}\\
		-b_{21} & -b_{22} & -b_{23} & d_{12} & d_{22}
	\end{bmatrix}
	\begin{bmatrix}
		\sigma_{xx}\\
		\sigma_{yy}\\
		\sigma_{xy}\\
		D_x\\
		D_y
	\end{bmatrix},
	\label{eq:piezo_vnotch_reduced_constitutive}
\end{equation}
The complex-potential construction uses six material roots $\mu_n$ and the auxiliary quantities $\chi_n$ and $\delta_n$~\cite{xu2000singularities}:
\begin{equation}
	\Phi
	=
	\sum_{n=1}^{6}c_n z_n^{\lambda+1},
	\qquad
	\Psi
	=
	(\lambda+1)
	\sum_{n=1}^{6}\delta_n c_n z_n^\lambda,
	\label{eq:piezo_vnotch_potentials}
\end{equation}
\begin{equation}
	z_n=x_1+\mu_n x_2
	=
	r\chi_n(\theta^r),
	\qquad
	\chi_n(\theta^r)
	=
	\cos\theta^r+\mu_n\sin\theta^r.
	\label{eq:piezo_vnotch_complex_coordinates}
\end{equation}
\begin{equation}
	g_1(m)g_3(m)+g_2^2(m)=0,
	\label{eq:piezo_vnotch_material_roots}
\end{equation}
\begin{align}
	g_1(m)
	&=
	d_{11}m^2-2d_{12}m+d_{22},
	\\
	g_2(m)
	&=
	b_{11}m^3
	-
	(b_{21}+b_{13})m^2
	+
	(b_{12}+b_{23})m
	-
	b_{22},
	\\
	g_3(m)
	&=
	a_{11}m^4
	-
	2a_{13}m^3
	+
	(2a_{12}+a_{33})m^2
	-
	2a_{23}m
	+
	a_{22}.
	\label{eq:piezo_vnotch_material_polynomials}
\end{align}
\begin{equation}
	\delta_n
	=
	\frac{g_2(\mu_n)}{g_1(\mu_n)},
	\qquad n=1,\ldots,6.
	\label{eq:piezo_vnotch_delta}
\end{equation}
For traction-free and electrically impermeable notch-faces, the homogeneous conditions and boundary eigenproblem are
\begin{equation}
	\sigma_{r\theta}(r,\pm\alpha)=0,
	\qquad
	\sigma_{\theta\theta}(r,\pm\alpha)=0,
	\qquad
	D_\theta(r,\pm\alpha)=0.
	\label{eq:piezo_vnotch_face_bc}
\end{equation}
\begin{equation}
	\mathbf K(\lambda)\mathbf c=\mathbf 0,
	\qquad
	\mathbf c=
	\begin{bmatrix}
		c_1 & c_2 & \cdots & c_6
	\end{bmatrix}^{T},
	\label{eq:piezo_vnotch_eigenproblem}
\end{equation}
\begin{equation}
	\mathbf K(\lambda)
	=
	\begin{bmatrix}
		\mathbf k_p(-\alpha;\lambda)
		\\
		\mathbf k_p(\alpha;\lambda)
	\end{bmatrix}.
	\label{eq:piezo_vnotch_boundary_matrix}
\end{equation}
\begin{equation}
	\bigl[\mathbf k_p(\theta^r;\lambda)\bigr]_{:,n}
	=
	\chi_n^\lambda(\theta^r)
	\begin{bmatrix}
		\sin\theta^r-\mu_n\cos\theta^r
		\\
		\chi_n(\theta^r)
		\\
		-\delta_n
	\end{bmatrix},
	\qquad n=1,\ldots,6.
	\label{eq:piezo_vnotch_boundary_column}
\end{equation}
Nontrivial eigenvectors exist when the determinant vanishes:
\begin{equation}
	\det\mathbf K(\lambda)=0.
	\label{eq:piezo_vnotch_characteristic}
\end{equation}
For reference, the corresponding Cartesian stress and electric displacement components of a separated eigensolution are~\cite{xu2000singularities}
\begin{equation}
	\begin{bmatrix}
		\sigma_{xx}\\
		\sigma_{yy}\\
		\sigma_{xy}\\
		D_x\\
		D_y
	\end{bmatrix}
	=
	\lambda(\lambda+1)r^{\lambda-1}
	\sum_{n=1}^{6}
	c_n\chi_n^{\lambda-1}(\theta^r)
	\begin{bmatrix}
		\mu_n^2\\
		1\\
		-\mu_n\\
		\delta_n\mu_n\\
		-\delta_n
	\end{bmatrix}.
	\label{eq:piezo_vnotch_explicit_fields}
\end{equation}

\subsection{Eigensolutions and modal amplitudes}
\label{subsec:vnotch_eigensolutions}
Each admissible exponent $\lambda_k$ is associated with an angular eigenfunction. The local elastic displacement and stress fields can be expanded as
\begin{align}
	\begin{bmatrix}
		u_r\\u_\theta
	\end{bmatrix}
	&\simeq
	\sum_{k\in\mathcal S}
	A_k r^{\lambda_k}
	\mathbf G^{(k)}(\theta^r),
	\label{eq:vnotch_displacement_field}
	\\
	\sigma_{ij}(r,\theta^r)
	&\simeq
	\sum_{k\in\mathcal S}
	A_k r^{\lambda_k-1}
	f_{ij}^{(k)}(\theta^r).
	\label{eq:vnotch_stress_field}
\end{align}
The corresponding coupled expansion for piezoelectric displacement, electric potential, stress, and electric displacement is
\begin{align}
	\begin{bmatrix}
		u_r \\ u_\theta \\ \phi
	\end{bmatrix}
	&\simeq
	\sum_{k\in\mathcal S}
	A_k r^{\lambda_k}
	\mathbf G^{(k)}(\theta^r),
	\label{eq:piezo_vnotch_displacement_field}
	\\
	\sigma_{ij}(r,\theta^r)
	&\simeq
	\sum_{k\in\mathcal S}
	A_k r^{\lambda_k-1}
	f_{ij}^{(k)}(\theta^r),
	\label{eq:piezo_vnotch_stress_field}
	\\
	D_i(r,\theta^r)
	&\simeq
	\sum_{k\in\mathcal S}
	A_k r^{\lambda_k-1}
	h_i^{(k)}(\theta^r).
	\label{eq:piezo_vnotch_electric_field}
\end{align}
The potential $\phi$ in Eq.~\eqref{eq:piezo_vnotch_displacement_field}
is the physical potential; the generalized boundary variable used in
the DBIE and GNTNN representation is $-\phi$.
For fixed local notch geometry, material properties, polarization, and notch-face conditions, the exponents and normalized angular functions are independent of remote loading. The loading and the remaining global geometry determine the amplitudes $A_k$. We retain two dominant elastic modes or three coupled piezoelectric modes in the numerical examples.

\subsection{Boundary representation of the notched plate}
\label{subsec:notch_bie_models}
For the finite V-notched plate, an artificial interface extending from the notch-tip divides the body into two subdomains. The DBIE in Eq.~\eqref{eq:DBIE_piezo} holds in each subdomain. Across their common interface, displacement and electric potential are continuous, while mechanical traction and normal electric displacement are in equilibrium:
\begin{equation}
	\mathbf u^+=\mathbf u^-,\qquad
	\mathbf t^++\mathbf t^-=\mathbf 0.
	\label{eq:notch_interface_conditions}
\end{equation}
Here, the electric entries of $\mathbf u$ and $\mathbf t$ are $-\phi$ and $D_n$, respectively. Equation~\eqref{eq:notch_interface_conditions} therefore enforces continuity of the physical potential and equilibrium of the normal electric displacement across the interface. The traction-free notch-faces remain physical boundaries. The subdomain representation introduces a radial interface from the notch tip, on which the GNTNNs represent near-tip generalized displacements and tractions. DBIE residuals are enforced in both subdomains.

\subsection{BBML boundary representation and collocation}
\label{subsec:bbml_boundary_training}

The BBML framework approximates the unknown boundary fields by NNs
and determines them by enforcing BIEs at selected boundary collocation
points. The NN inputs are the boundary coordinates $(x_1,x_2)$, and
the outputs are the boundary quantities that remain unknown after
the prescribed boundary conditions have been applied. For coupled
piezoelectric problems, these generalized quantities are selected from $u_1$,
$u_2$, $-\phi$, $t_1$, $t_2$, and $D_n$ according to the boundary
conditions. For linear elasticity, the electric components are
omitted. The BBML representation of regular boundary fields follows
Ref.~\cite{zhang2026novel}; the near-tip GNTNN representation is
introduced below.

A fully connected feed-forward network, or a collection of such
networks, represents the unknown boundary quantities. For one hidden
layer with $M$ neurons, an output component can be written as
\begin{equation}
	\widehat q_A(\mathbf{x};\boldsymbol\theta)
	=
	\sum_{a=1}^{M}
	W_{Aa}\,
	\rho(w_{a1}x_1+w_{a2}x_2+b_a)
	+c_A,
	\qquad \mathbf{x}\in\Gamma,
	\label{eq:bbml_boundary_nn}
\end{equation}
where $\rho$ is an activation function and $\boldsymbol\theta$
collects the NN weights and biases. For deeper networks, additional
hidden-layer transformations precede the output layer. The trainable
parameters are network parameters rather than boundary nodal degrees
of freedom. Prescribed boundary quantities enter the BIEs directly,
while the NNs represent the unknown quantities.

Let $\boldsymbol\Theta$ collect the regular NN parameters, GNTNN
parameters, and trainable loading coefficients. At a boundary
collocation point $\boldsymbol\xi_k$, substitution of the predicted
and prescribed boundary quantities into the appropriate BIE gives
a residual vector $\mathbf R_k(\boldsymbol\Theta)$. The BIE
contribution to the training loss is~\cite{zhang2024boundary}
\begin{equation}
	\mathcal L_{\mathrm{BIE}}(\boldsymbol\Theta)
	=
	\frac{1}{N_c}
	\sum_{k=1}^{N_c}
	\left\|\mathbf R_k(\boldsymbol\Theta)\right\|_2^2,
	\label{eq:BBML_BIE_loss}
\end{equation}
where $N_c$ is the number of boundary collocation points. The
trainable parameters are optimized by minimizing the BIE residuals
together with the constraints introduced below. Once the boundary
solution is obtained, internal fields are evaluated using the
boundary integral representation.

\begin{figure}[pos=htbp]
	\centering
	\includegraphics[scale=0.9]{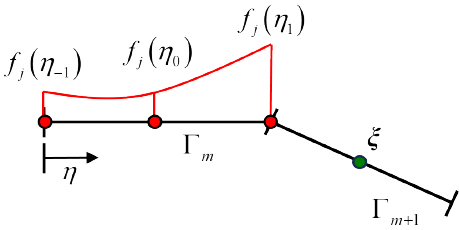}
	\caption{Node-based evaluation with quadratic shape-function
		interpolation on a regular boundary element. The NN provides
		the unknown boundary quantities at three interpolation nodes;
		quadratic shape functions provide their values at Gaussian
		integration points. BIE residuals are enforced at boundary
		collocation points.}
	\label{fig:bbml_collocation}
\end{figure}

The collocation points $\boldsymbol\xi_k$ are the source points at
which the BIE residuals are enforced. The field point $\mathbf{x}$
varies along the boundary during integration. On regular boundary
segments, Gaussian quadrature points are used to evaluate the
integrals, while the NN is evaluated at the nodes of discontinuous
quadratic elements. The nodal values are interpolated to the
Gaussian points using quadratic shape functions. These three sets
of points serve different purposes and need not coincide, as
illustrated in Fig.~\ref{fig:bbml_collocation}.

For a regular boundary segment $\Gamma_m$ parameterized by
$\eta\in[-1,1]$, a representative BIE integral is approximated by
\begin{equation}
	\int_{\Gamma_m}
	\mathcal K_{IJ}(\mathbf{x},\boldsymbol\xi)
	f_J(\mathbf{x})\,\mathrm{d}\Gamma
	\approx
	\sum_{g=1}^{G}
	\mathcal K_{IJ}(\mathbf{x}_g,\boldsymbol\xi)
	f_J(\mathbf{x}_g)\,
	w_gJ(\eta_g),
	\label{eq:bbml_segment_quadrature}
\end{equation}
where $\mathcal K_{IJ}$ denotes the relevant BIE kernel,
$\mathbf{x}_g=\mathbf{x}(\eta_g)$ is a Gaussian integration point,
$w_g$ is its weight, and
$J(\eta_g)=\|\mathrm{d}\mathbf{x}/\mathrm{d}\eta\|$.
For the quadratic element, the boundary quantity at a Gaussian
point is obtained from its values at the three interpolation nodes:
\begin{equation}
	f_J(\mathbf{x}_g)
	\approx
	\sum_{a=1}^{3}
	N_a(\eta_g)f_J(\mathbf{x}_a),
	\label{eq:bbml_node_interpolation}
\end{equation}
where $N_a$ is a quadratic shape function and $\mathbf{x}_a$ is
the corresponding interpolation node. Unknown nodal values are
obtained from the NN; prescribed boundary values are assigned
according to the boundary conditions. When a source point lies on
an integration segment, the corresponding singular integral is
treated separately from the regular quadrature expression in
Eq.~\eqref{eq:bbml_segment_quadrature}.

In conventional collocation BEM, nodal boundary values are the
unknown degrees of freedom. In BBML, the NN parameters determine
the unknown boundary fields, while the collocation points sample
the BIE residuals used for training.

For the V-notched plate, the regular boundary fields enter the
DBIE residuals of the two subdomains, and the interface conditions
in Eq.~\eqref{eq:notch_interface_conditions} are imposed across
their common boundary. Near the notch tip, the GNTNN power-law
representation introduced in
Section~\ref{sec:generalized_notch_tip_nn} replaces the regular
NN approximation. Its singular exponents and the mode-selective
loading coefficients are trained together with the regular
boundary-field parameters.

\section{Generalized notch-tip neural networks (GNTNNs)}
\label{sec:generalized_notch_tip_nn}

\begin{figure}[pos=htbp]
	\centering
	\includegraphics[scale=0.65]{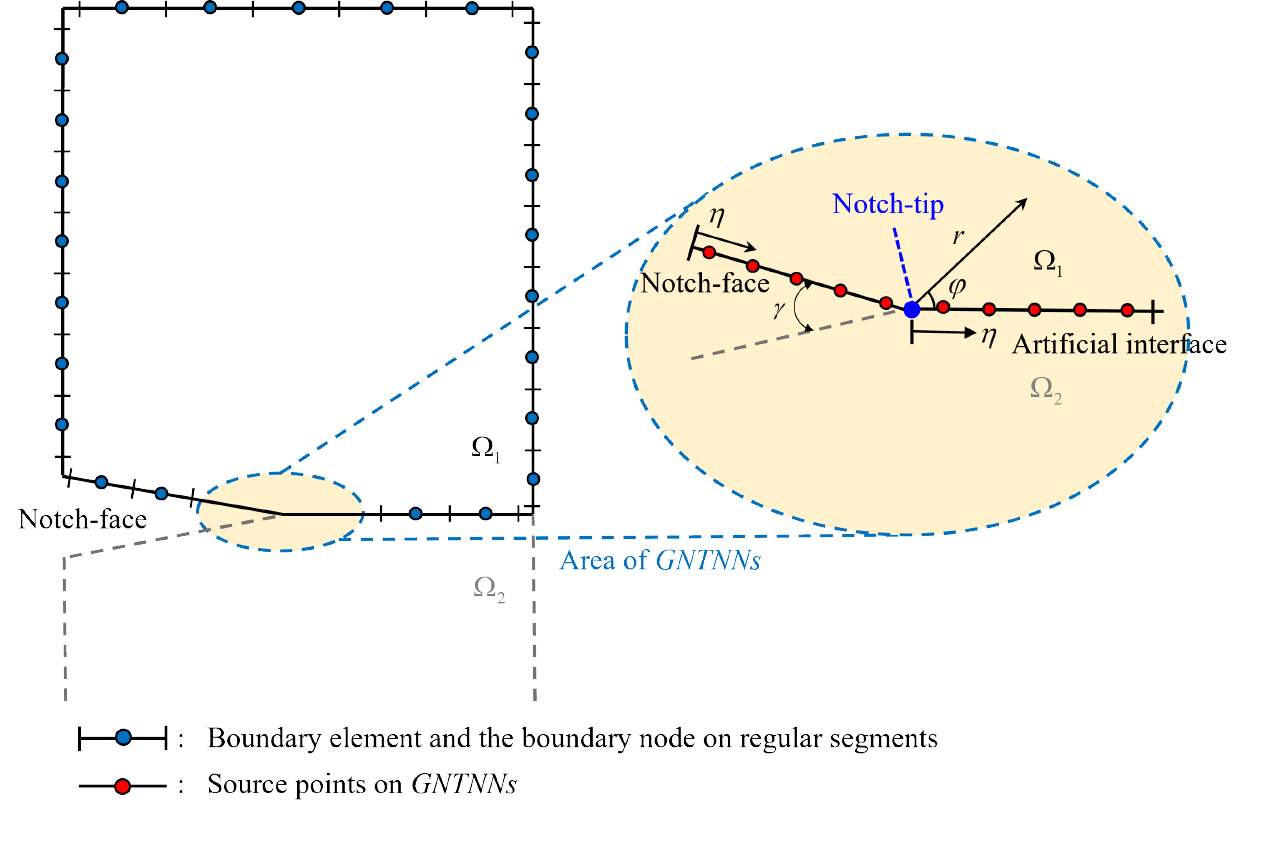}
	\caption{Boundary representation near the V-notch tip. Blue
		points denote nodes on regular boundary segments, and red
		points denote source points on the GNTNN segments.}
	\label{fig:gntnn_region}
\end{figure}

Building on the eigensolution expansion introduced in
Section~\ref{subsec:vnotch_eigensolutions}, the GNTNNs represent
the near-tip fields using dominant power-law terms and an
additional higher-order term. Figure~\ref{fig:gntnn_region}
shows the near-tip segments of the notch face and artificial
interface on which the GNTNNs are used.

On each near-tip segment, let $\eta\in[-1,1]$ denote the local
coordinate. We define
\begin{equation}
	q_\pm(\eta)=1\pm\eta.
	\label{eq:gntnn_local_coordinate}
\end{equation}
The plus sign is used when the notch tip lies at $\eta=-1$,
and the minus sign is used when it lies at $\eta=1$.
In either case, $q_\pm$ vanishes at the tip and increases
away from it. The GNTNN fields are expressed directly in
this local coordinate.

For the generalized displacement components, including
$u_3=-\phi$, the GNTNN approximation is
\begin{equation}
	u_I(\eta)
	=
	\sum_{k=1}^{N_d}
	d_{Ik}q_\pm(\eta)^{\lambda_k}
	+
	d_{I\boldsymbol{\zeta}}
	q_\pm(\eta)^{
		\mathcal N_{\boldsymbol{\zeta}}(\eta)},
	\qquad I=1,2,3.
	\label{eq:GNTNN_dis}
\end{equation}
The corresponding generalized traction components, including
$t_3=D_n$, are represented by
\begin{equation}
	t_I(\eta)
	=
	\sum_{k=1}^{N_d}
	e_{Ik}q_\pm(\eta)^{\lambda_k-1}
	+
	e_{I\boldsymbol{\zeta}}
	q_\pm(\eta)^{
		\mathcal N_{\boldsymbol{\zeta}}(\eta)-1},
	\qquad I=1,2,3.
	\label{eq:GNTNN_tra}
\end{equation}

Here, $N_d$ is the number of retained dominant eigensolutions,
and $\lambda_k$ is the exponent of the $k$th eigensolution.
The coefficients $d_{Ik}$ and $e_{Ik}$ are independently
trainable parameters for the generalized displacement and
traction components. In particular, the traction representation
is trained separately rather than obtained by differentiating
Eq.~\eqref{eq:GNTNN_dis}. The coefficients
$d_{I\boldsymbol{\zeta}}$ and $e_{I\boldsymbol{\zeta}}$ are
also trainable constants. For purely elastic problems, the
electric components are omitted and $I=1,2$.

The exponents $\lambda_k$ are unknown and are identified during
training. The additional terms account for higher-order and
regular contributions that are not explicitly included in the
retained eigensolutions. Such contributions can become more
significant as the GNTNN region extends farther from the notch
tip.

The exponent $\mathcal N_{\boldsymbol{\zeta}}(\eta)$ in the
additional term is generated by an NN with trainable parameters
$\boldsymbol{\zeta}$. For compactness, the same notation is used
for the effective exponent associated with each displacement or
traction component, with the component and field-type indices
suppressed. Away from the tip, the variable power-law term is
evaluated as
\[
q_\pm(\eta)^{\mathcal N_{\boldsymbol{\zeta}}(\eta)}
=
\exp\!\left[
\mathcal N_{\boldsymbol{\zeta}}(\eta)
\ln q_\pm(\eta)
\right].
\]
Assuming $\lambda_1\leq\cdots\leq\lambda_{N_d}$, we constrain
the effective exponent throughout the GNTNN segment by
\begin{equation}
	\mathcal N_{\boldsymbol{\zeta}}(\eta)
	>
	\lambda_{N_d}.
	\label{eq:zeta_constraint}
\end{equation}
This constraint gives the additional term a higher local
power-law order than the retained terms and reduces competition
between them near the tip.

The GNTNNs follow the singularity-aware representation used for
cracks in Ref.~\cite{zhang2026novel}. In the present V-notch
formulation, the near-tip exponents are identified during training
because their values are not prescribed in advance.

The characteristic angular functions do not appear explicitly
in Eqs.~\eqref{eq:GNTNN_dis} and~\eqref{eq:GNTNN_tra}.
Each notch-face or interface segment has a fixed angular
position, so the value of an angular function on that segment
is absorbed into the corresponding trainable coefficients.
After identifying the exponents, the angular functions are
reconstructed from the computed internal fields.

\subsection{Evaluation of the integrals containing GNTNNs}
\label{subsec:notch_dbie_singular_integration}

In the DBIE-based multi-domain formulation, the near-tip
integrals involve two kernel--field products. The traction
fundamental-solution kernel is strongly singular, whereas
the generalized displacement remains finite at the notch tip.
The displacement fundamental-solution kernel is weakly
singular, but it is multiplied by the generalized traction.
The retained traction terms in Eq.~\eqref{eq:GNTNN_tra}
behave as $q_\pm(\eta)^{\lambda_k-1}$ and are integrable
at the tip for $0<\lambda_k<1$.

Source points are placed away from the tip. When a source
point lies on a near-tip segment, the
traction-kernel--displacement integral retains its
principal-value treatment. To evaluate the
displacement-kernel--traction integral, define an
antiderivative of Eq.~\eqref{eq:GNTNN_tra}:
\begin{align}
	T_I(\eta)
	&=
	\pm\sum_{k=1}^{N_d}
	\frac{e_{Ik}}{\lambda_k}
	q_\pm(\eta)^{\lambda_k}
	\nonumber\\
	&\quad+
	e_{I\boldsymbol{\zeta}}
	\int_{\eta_{\mathrm{tip}}}^{\eta}
	q_\pm(s)^{
		\mathcal N_{\boldsymbol{\zeta}}(s)-1}
	\,\mathrm{d}s,
	\label{eq:gntnn_traction_primitive}
\end{align}
where $\eta_{\mathrm{tip}}=\mp1$. Thus,
$T_I'(\eta)=t_I(\eta)$ and
$T_I(\eta_{\mathrm{tip}})=0$ for positive retained and
closure exponents.

The closure contribution remains an integral because its
exponent varies along the segment. In particular,
$\pm q_\pm(\eta)^{\mathcal N_{\boldsymbol{\zeta}}(\eta)}
/\mathcal N_{\boldsymbol{\zeta}}(\eta)$ is not an
antiderivative of the closure traction: its derivative
also contains a term involving
$\mathcal N_{\boldsymbol{\zeta}}'(\eta)$.

We evaluate the closure part $T_{I,\mathrm{NN}}$ by numerical
quadrature. Let $b=q_\pm(\eta)$ and
$s(v)=\eta_{\mathrm{tip}}\pm bv^3$. Then
\begin{align}
	T_{I,\mathrm{NN}}(\eta)
	&=
	\pm 3e_{I\boldsymbol{\zeta}}b
	\int_0^1
	v^2(bv^3)^{
		\mathcal N_{\boldsymbol{\zeta}}(s(v))-1}
	\,\mathrm{d}v
	\nonumber\\
	&\approx
	\pm 3e_{I\boldsymbol{\zeta}}b
	\sum_{m=1}^{N_q}
	w_m v_m^2
	(bv_m^3)^{
		\mathcal N_{\boldsymbol{\zeta}}(s(v_m))-1},
	\label{eq:gntnn_variable_exponent_quadrature}
\end{align}
where $\{v_m,w_m\}_{m=1}^{N_q}$ are Gauss--Legendre nodes
and weights on $[0,1]$, and $N_q=32$ in the computations.
The cubic mapping concentrates evaluation points near the
notch tip, and the NN exponent is evaluated at each mapped
point.

When a source point $\eta_0\in(-1,1)$ lies on the near-tip
segment, the displacement kernel contains a logarithmic
term $\ln|\eta-\eta_0|$. For this term, integration by parts
gives
\begin{align}
	\int_{-1}^{1}
	t_I(\eta)\ln|\eta-\eta_0|
	\,\mathrm{d}\eta
	={}&
	\left[
	T_I(\eta)\ln|\eta-\eta_0|
	\right]_{-1}^{1}
	\nonumber\\
	&-
	\operatorname{p.v.}
	\int_{-1}^{1}
	\frac{T_I(\eta)}{\eta-\eta_0}
	\,\mathrm{d}\eta .
	\label{eq:gntnn_notch_log_integration}
\end{align}
The remaining principal-value integral is regularized as
\begin{align}
	\operatorname{p.v.}
	\int_{-1}^{1}
	\frac{T_I(\eta)}{\eta-\eta_0}
	\,\mathrm{d}\eta
	={}&
	\int_{-1}^{1}
	\frac{T_I(\eta)-T_I(\eta_0)}
	{\eta-\eta_0}
	\,\mathrm{d}\eta
	\nonumber\\
	&+
	T_I(\eta_0)
	\ln\!\frac{1-\eta_0}{1+\eta_0}.
	\label{eq:gntnn_notch_pv_regularization}
\end{align}
The regularized integrand has the finite limiting value
$T_I'(\eta_0)=t_I(\eta_0)$ and can be evaluated numerically.
The same treatment applies in both subdomains, with opposite
outward tractions on their common interface.

\section{Identification of singular exponents by inverse modal-amplitude control}
\label{sec:inverse_design_mode_identification}

Under general external loading, several eigensolutions may contribute
to the near-tip field. Over a finite sampling range, their power-law
terms can be difficult to separate, making the identification of
individual exponents poorly conditioned. We therefore adjust the
external loading to obtain a response dominated by one selected
eigensolution.

For the $j$th eigensolution, the ideal modal state is
\begin{equation}
	A_j\neq 0,
	\qquad
	A_k=0,
	\quad k\neq j,
	\label{eq:target_modal_amplitudes}
\end{equation}
where $A_j$ is the target modal amplitude. This equation describes
the intended mode selection; it is not imposed as an equality
constraint in the training loss.

The applied loading is parameterized by dimensionless coefficients
collected in
\begin{equation}
	\boldsymbol{\eta}
	=
	\begin{bmatrix}
		\eta_1 & \eta_2 & \cdots & \eta_{N_L}
	\end{bmatrix}^{T},
	\label{eq:loading_coefficient_vector}
\end{equation}
where each coefficient scales a prescribed normalized mechanical
or electric loading component. The components and their reference
quantities are specified in the corresponding numerical examples.

For each loading configuration, one coefficient is fixed to unity.
The remaining coefficients are trainable and satisfy
\begin{equation}
	\eta_m\in(-1,1).
	\label{eq:secondary_loading_bounds}
\end{equation}
These bounds are enforced through a hyperbolic-tangent
parameterization. Because the governing problem is linear,
uniform scaling of the loading vector changes the field
amplitudes but not the singular exponents. The optimization
therefore adjusts the relative loading components.

The loading coefficients and GNTNN parameters are optimized
together for each target branch. When the resulting near-tip
response is dominated by that branch, its exponent can be
identified from the radial dependence of the boundary fields.
The effectiveness of this strategy depends on whether the
prescribed loading space contains a direction that sufficiently
reduces the contributions of other modes. The elastic and
piezoelectric loading configurations are given in the
corresponding numerical sections.

\section{Identification of characteristic angular functions from computed fields}
\label{sec5.2}

After identifying an exponent and selecting a loading that favors its eigensolution, we approximate the angular dependence of the corresponding near-tip fields from numerical data.

Given several field components sampled on an angular grid, the identification of their angular dependence is formulated as a parametric regression problem.

\begin{figure}[pos=htbp]
	\centering
	\includegraphics[scale=0.9]{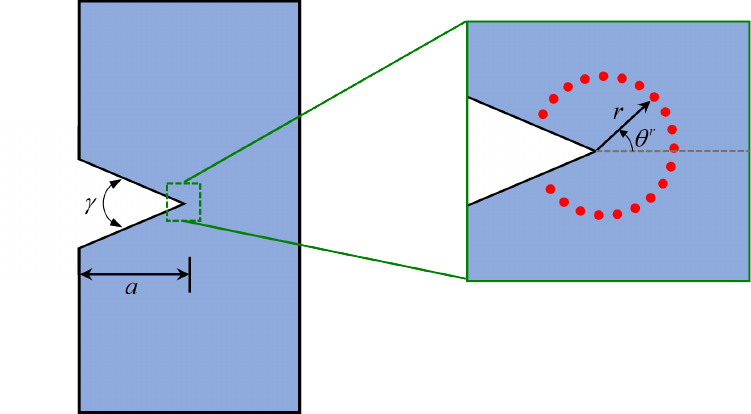}
	\caption{Sampling points located on a circular arc near the notch-tip used for extracting the angular variation of the near-tip fields.}
	\label{fig:CPT5_Internal_nodes}
\end{figure}

As illustrated in Fig.~\ref{fig:CPT5_Internal_nodes}, the displacement components $u_r$ and $u_\theta$, together with the field components used in the regression, are evaluated at internal sampling points from the BIE solution.
These sampling nodes are located on a circular arc centered at the notch-tip with radius $r$. 
Sampling in the material interior avoids evaluating the fields directly on the notch faces; the accuracy still depends on the internal-field evaluation and the selected radius.

To ensure that the extracted data are dominated by the leading singular field, the sampling radius $r$ must be sufficiently small. 
A sufficiently small radius limits contributions from higher-order terms, provided that the numerical evaluation remains accurate near the tip. 
In the present study, the sampling radius is chosen as
\begin{equation}
	r = 10^{-4}a,
\end{equation}
where $a$ is the characteristic notch length. The trigonometric representation below is a regression model for the sampled angular dependence. In particular, for piezoelectric materials with complex material roots it should be interpreted as a numerical approximation, rather than a prescribed analytical eigenfunction. No characteristic equation is solved to fit these functions.

\subsection{Learning model}

Let $\{\theta_j^{r}\}_{j=1}^{M}$ denote the $M$ angular sampling points on the circular arc of radius $r$, and let $\mathbf{y}^{(p)}\in\mathbb{R}^{M}$ be the sampled values of the $p$-th field component, such as $u_r$, $u_\theta$, $\sigma_{rr}$, $\sigma_{\theta\theta}$, or $\sigma_{r\theta}$, at these angles.
Each sampled field component is normalized before fitting, and the fitted shape is interpreted using the same normalization.
We introduce a trainable frequency vector $\mathbf{k}=(k_1,\ldots,k_N)$ and approximate each component using a trigonometric representation by
\begin{equation}
	\hat{y}^{(p)}(\theta^{r};\mathbf{k},\mathbf{c}^{(p)})
	=
	\sum_{i=1}^{N}
	\left(
	A_i^{(p)} \sin(k_i\theta^{r}) + B_i^{(p)} \cos(k_i\theta^{r})
	\right),
	\label{eq:model_pred}
\end{equation}
where $\mathbf{c}^{(p)}=\{A_i^{(p)},B_i^{(p)}\}_{i=1}^{N}$ are coefficients specific to each field component.

The frequency vector $\mathbf{k}$ is shared across the fitted field components, while the coefficients are component-specific. This shared basis is a modeling choice that couples the regression of the sampled components; it does not assert that every exact electroelastic eigenfunction is a finite trigonometric series.
The resulting regression problem has a separable nonlinear least-squares structure, with the frequencies acting as shared nonlinear parameters and the component-specific coefficients acting as linear parameters~\cite{kaufman1992separable}.
It allows the sampled fields to inform a common angular basis, with separate coefficients for each field component.

The multi-output regression loss is~\cite{micchelli2005learning}
\begin{equation}
	\mathcal{L}(\mathbf{k},\{\mathbf{c}^{(p)}\}_{p=1}^{P})
	=
	\frac{1}{M}
	\sum_{p=1}^{P}
	\left\|
	\hat{\mathbf{y}}^{(p)}(\mathbf{k},\mathbf{c}^{(p)})
	-\mathbf{y}^{(p)}
	\right\|_2^2,
	\label{eq:loss_joint}
\end{equation}
where $P$ is the number of fitted field components and
$\hat{\mathbf{y}}^{(p)}\in\mathbb{R}^{M}$ collects the predicted values at all sampling angles $\theta_j^r$.
Here, $\mathbf{y}^{(p)}$ denotes the normalized sampled data, and $\|\cdot\|_2$ is the Euclidean norm, defined for $\mathbf{v}\in\mathbb{R}^{M}$ by
\[
\|\mathbf{v}\|_2
=
\left(\sum_{j=1}^{M}v_j^2\right)^{1/2}.
\]
Thus, each term in Eq.~\eqref{eq:loss_joint} is the mean squared error for one normalized field component.

\subsection{Loss optimization}

The model parameters are obtained by minimizing the loss function
\eqref{eq:loss_joint}.
Since the prediction \eqref{eq:model_pred} depends smoothly on both
the frequencies and the coefficients, gradient-based optimization
methods can be applied.

For fixed frequencies $\mathbf{k}$, the coefficients
$\mathbf{c}^{(p)}$ are computed by solving a ridge-regularized
least-squares problem.
Introducing the feature matrix
\begin{equation}
	\mathbf{X}(\mathbf{k})=
	\begin{bmatrix}
		\cos(k_1\theta_1^r) & \sin(k_1\theta_1^r) & \cdots &
		\cos(k_N\theta_1^r) & \sin(k_N\theta_1^r)\\
		\vdots & \vdots & & \vdots & \vdots \\
		\cos(k_1\theta_M^r) & \sin(k_1\theta_M^r) & \cdots &
		\cos(k_N\theta_M^r) & \sin(k_N\theta_M^r)
	\end{bmatrix},
\end{equation}
the coefficient vector is ordered as
$\mathbf{c}^{(p)}
=[B_1^{(p)},A_1^{(p)},\ldots,B_N^{(p)},A_N^{(p)}]^{\mathrm T}$,
and the optimal coefficients are obtained as
\begin{equation}
	\mathbf{c}^{(p)\ast}(\mathbf{k})
	=
	\arg\min_{\mathbf{c}}
	\left[
	\left\|
	\mathbf{X}(\mathbf{k})\mathbf{c}-\mathbf{y}^{(p)}
	\right\|_2^2
	+
	\lambda_{\mathrm{ridge}}\|\mathbf{c}\|_2^2
	\right].
	\label{eq:ridge}
\end{equation}
Here, $\lambda_{\mathrm{ridge}}=10^{-10}$ is the ridge
regularization parameter used in the coefficient fit.

Substituting $\mathbf{c}^{(p)\ast}(\mathbf{k})$ into
Eq.~\eqref{eq:loss_joint} gives an outer objective depending only
on the frequencies. The ridge term stabilizes the inner coefficient
fits; the outer objective remains the data-fit loss in
Eq.~\eqref{eq:loss_joint}. We minimize it using the limited-memory
BFGS (L-BFGS) algorithm~\cite{liu1989limited}.

The number of retained frequencies $N$ controls the flexibility
of the representation.
In practice, a small number of modes ($N=2$--$4$) is sufficient
to capture the dominant angular variation.
The coefficient regularization parameter is fixed at
$\lambda_{\mathrm{ridge}}=10^{-10}$ in the calculations reported here.

\section{Numerical examples for linear elastic notch analysis}

In this section, the proposed BBML framework is first validated using purely elastic V-notch problems.
For the isotropic plate and symmetric notch geometry considered here, the opening- and shear-type eigenbranches have known characteristic equations.
This provides a suitable benchmark validation for assessing the accuracy of the proposed BBML method before its extension to piezoelectric V-notch analysis.

The numerical results are compared with the traction-free isotropic eigenfield solution of Williams~\cite{williams1952stress}, summarized in Section~\ref{subsec:vnotch_elastic}, including the characteristic equations~\eqref{eq:vnotch_symmetric} and~\eqref{eq:vnotch_antisymmetric}.

The BBML framework is implemented in Python using
\texttt{TensorFlow~2.0}, with the L-BFGS~\cite{liu1989limited} algorithm
used to optimize the NN parameters.
Depending on the computational requirements, simulations
are performed either on a local workstation running
64-bit Windows, with a 2.90~GHz Intel Core i7 processor
and 32~GB of RAM, or on the high-performance computing
(HPC) cluster at the University of Siegen.

\subsection{Problem description and loading configurations}

\begin{figure}[pos=htbp]
	\centering
	\includegraphics[scale=0.9]{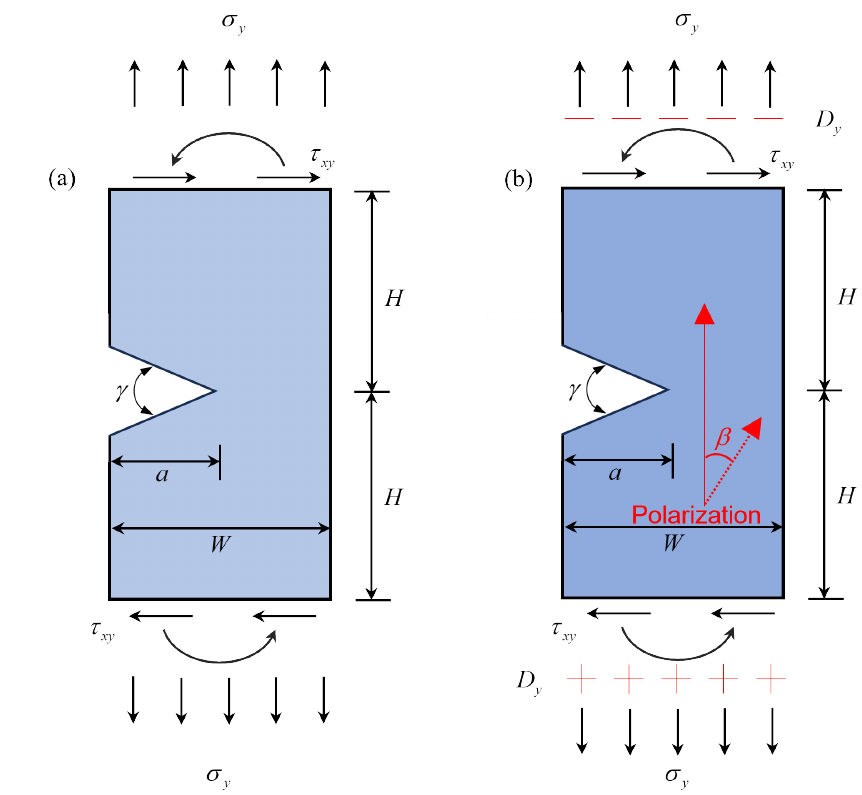}
	\caption{Loading configurations for the V-notched plates:
		(a) elastic plate with normal and shear traction components, and
		(b) piezoelectric plate with normal traction, electric displacement, and shear traction components.}
	\label{fig:CPT5_loading_case}
\end{figure}

As illustrated in Fig.~\ref{fig:CPT5_loading_case}(a), the applied
mechanical loading is represented by the loading vector
\[
\boldsymbol{\ell}(\boldsymbol{\eta})
=
\begin{bmatrix}
	\sigma_{yy}\\
	\tau_{xy}
\end{bmatrix}
=
\begin{bmatrix}
	\eta_1\sigma_0\\
	\eta_2\sigma_0
\end{bmatrix},
\]
where $\sigma_0$ denotes the reference mechanical traction.
Its numerical value is set to unity in the computation.
The dimensionless coefficients $\eta_1$ and $\eta_2$ specify the relative contributions of the two applied loading components.
The bending moments accompanying the shear traction component balance the moment generated by the applied shear tractions.

Two modal-amplitude-control configurations are considered:
\begin{itemize}
	\item \textbf{Case 1: Normal traction reference loading configuration}
	\[
	\eta_1=1,
	\qquad
	\eta_2\in(-1,1).
	\]
	
	\item \textbf{Case 2: Shear traction reference loading configuration}
	\[
	\eta_2=1,
	\qquad
	\eta_1\in(-1,1).
	\]
\end{itemize}

In each configuration, the coefficient fixed to unity defines the primary normalized loading component, while the other coefficient represents a trainable secondary loading contribution.
The bound $|\eta_i|<1$ ensures that the magnitude of the trainable secondary component does not exceed that of the fixed reference component.
In the numerical implementation, this bound is enforced through a smooth hyperbolic-tangent parameterization.

For isotropic linear elastic V-notch problems, the opening- and shear-dominant eigensolutions are analytically decoupled.
For the symmetry-compatible loading configurations examined here, a secondary coefficient close to zero is expected when the primary loading excites the target branch.

The elastic V-notch eigenvalue spectrum is examined over the range of opening angles specified below.
The two loading configurations are used to control the modal amplitudes and facilitate the identification of the opening- and shear-dominant singular branches.

The NNs employ the \textit{Tanh} activation function and contain three hidden layers with 20 neurons in each layer.
The number of Gaussian quadrature points is set to 32 and the training is performed for 50{,}000 epochs.

\subsection{Sensitivity analysis}

A sensitivity analysis examines the influence of the GNTNN region size and finite plate geometry on the identified exponents.
The present study focuses on parameters specific to the V-notch problem, namely the size of the GNTNNs region, the notch-length ratio $a/W$, and the plate-height ratio $H/W$.
The notch-opening angle is fixed as $\gamma=45^\circ$, for which the analytical singular exponents are $\lambda_1=0.5050$ and $\lambda_2=0.6597$.

\subsubsection{Sensitivity analysis of the size of the GNTNNs region}

\begin{figure}[pos=htbp]
	\centering
	\includegraphics[scale=0.9]{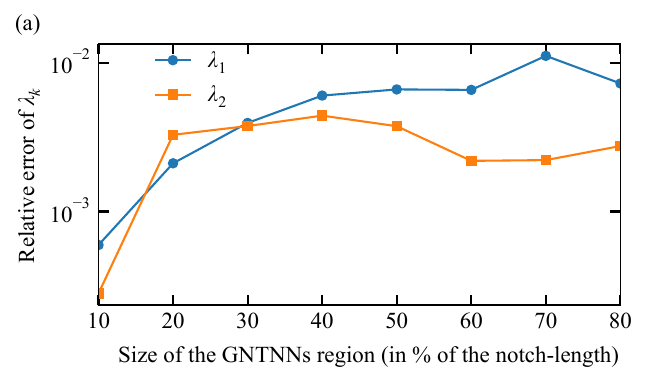}
	\caption{Influence of the size of the GNTNNs region on the identified singular exponents for $\gamma=45^\circ$, $a/W=0.3$, and $H/W=1.5$.}
	\label{fig:CPT5_GNTNN_Sizes}
\end{figure}

The influence of the size of the GNTNNs region is first examined.
The notch-length ratio and plate-height ratio are fixed as $a/W=0.3$ and $H/W=1.5$, respectively.
Traction-free boundary conditions are imposed on the notch-faces.

As shown in Fig.~\ref{fig:CPT5_GNTNN_Sizes}, when the size of the GNTNNs region is set to $10\%$ of the notch-length, the relative errors of both identified singular exponents remain below $10^{-3}$.
Within this compact region, the near-tip field is sufficiently dominated by the retained asymptotic terms.
As the region size increases beyond $10\%$, the identification errors increase overall and generally remain between $10^{-3}$ and $10^{-2}$, although some fluctuations are observed.
The identification of $\lambda_k$ is particularly sensitive to the size of the GNTNNs region because it directly governs the radial power-law variation through the terms $r^{\lambda_k}$ and $r^{\lambda_k-1}$ in Eqs.~\eqref{eq:GNTNN_dis} and~\eqref{eq:GNTNN_tra}, respectively.
Although the additional NN-based term provides a flexible approximation of the truncated higher-order contribution, a single corrective term may not fully represent the increasingly significant higher-order and non-singular field components over an enlarged region.
Consequently, the identified singular exponents may deviate to compensate for these unresolved contributions.
Based on these results, the size of the GNTNNs region is set to $10\%$ of the notch-length in the subsequent analyses.

\subsubsection{Sensitivity analysis of the notch-length and plate-height ratios}

\begin{figure}[pos=htbp]
	\centering
	\includegraphics[scale=0.9]{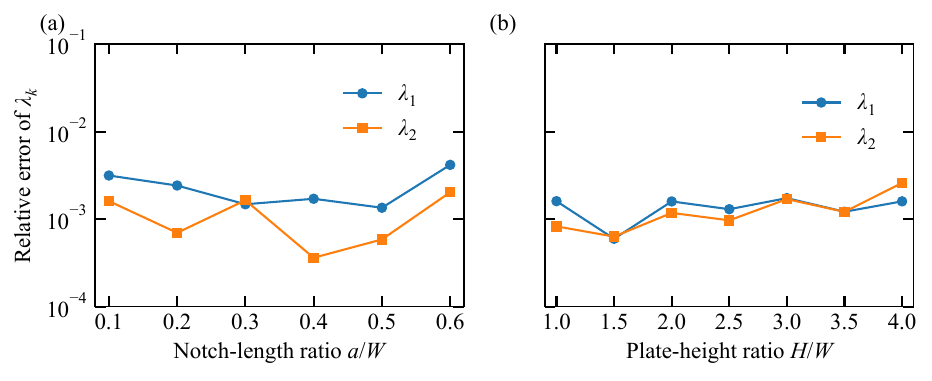}
	\caption{Influence of the finite plate geometry on the relative errors of the identified singular exponents:
		(a) Effect of the notch-length ratio $a/W$, and
		(b) effect of the plate-height ratio $H/W$.}
	\label{fig:CPT5_CL_Sizes}
\end{figure}

The influence of the finite plate geometry is examined by varying the notch-length ratio $a/W$ and the plate-height ratio $H/W$.

Figure~\ref{fig:CPT5_CL_Sizes}(a) shows the relative errors of the identified singular exponents for notch-length ratios ranging from $a/W=0.1$ to $0.6$.
The errors of both $\lambda_1$ and $\lambda_2$ remain below $5\times10^{-3}$ over the entire range.
Most of the errors are of the order of $10^{-3}$, while several results for $\lambda_2$ fall below $10^{-3}$.
Although small fluctuations are observed, neither identified exponent shows a systematic dependence on the notch-length ratio.

Figure~\ref{fig:CPT5_CL_Sizes}(b) presents the corresponding results for plate-height ratios ranging from $H/W=1$ to $4$.
The relative errors of both singular exponents remain below $3\times10^{-3}$ for all considered plate-heights and are predominantly of the order of $10^{-3}$.
No systematic increase or decrease in the error is observed as the plate-height ratio varies.

The identified exponents remain close to their analytical values over the considered notch-length and plate-height ratios.
Although the numerical calculations are performed on finite plates, the identified exponents agree closely with the analytical solutions derived from the V-notch problem in an infinite domain.
The singular exponents are governed by the local notch geometry, material properties, and notch-face boundary conditions.
The finite plate geometry influences the global response and the amplitudes of the individual eigensolutions, but does not alter their theoretical singular exponents.
The small variations observed in Fig.~\ref{fig:CPT5_CL_Sizes} are therefore attributed to the numerical identification procedure.

\subsection{Identification of singular exponents for isotropic linear elastic V-notch problems}

\begin{figure}[pos=htbp]
	\centering
	\includegraphics[scale=0.9]{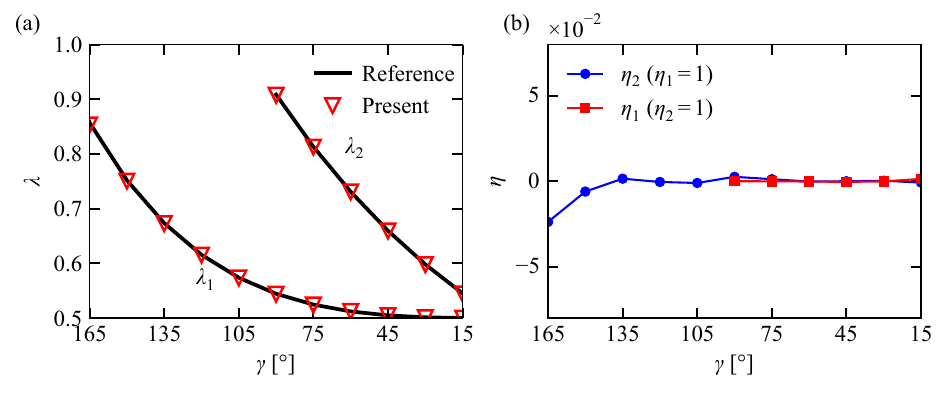}
	\caption{Singular exponent identification for the isotropic linear elastic
		V-notch problem:
		(a) comparison between the BBML results and reference values obtained by
		numerically solving the characteristic equations
		\eqref{eq:vnotch_symmetric} and \eqref{eq:vnotch_antisymmetric} for the
		opening- and shear-dominant eigensolutions, respectively; and
		(b) optimized opening- and shear-mode loading parameters.}
	\label{fig:CPT5_Elastic_Exponents}
\end{figure}

In this subsection, the singular exponents are first identified for an isotropic linear elastic V-notch problem with opening angle $\gamma$ ranging from $15^\circ$ to $165^\circ$ in increments of $15^\circ$, as shown in Fig.~\ref{fig:CPT5_Elastic_Exponents}(a).
The elastic parameter study focuses on finite opening angles and does not include the crack limit $\gamma=0^\circ$; this limit is included in the piezoelectric parameter study below.
The limiting case $\gamma = 180^\circ$ corresponds to a flat surface, for which the notch-tip stress singularity disappears.

The singular exponents identified by the proposed BBML framework agree closely with the analytical solutions, demonstrating the accuracy of the method in extracting the admissible eigenvalues governing the near-tip fields.

The exponent $\lambda_1$ increases gradually with the notch-opening angle $\gamma$, indicating that the opening-dominant singularity becomes weaker and approaches the non-singular limit as $\lambda_1$ tends to unity.

Throughout the considered range, the exponent of the opening-dominant eigensolution remains smaller than that of the shear-dominant eigensolution.
Therefore, when both eigensolutions have nonzero modal amplitudes, the opening-dominant eigensolution governs the leading-order local asymptotic near-tip singular stress field.

Figure~\ref{fig:CPT5_Elastic_Exponents}(b) compares the optimized opening- and shear-mode loading parameters.
For the opening-mode case, $\eta_1=1$, while the optimized shear-loading coefficient $\eta_2$ is much smaller than the tensile component.
Conversely, for the shear-mode case, $\eta_2=1$, while the tensile-loading coefficient $\eta_1$ is reduced to a negligible value.

This behavior is consistent with the separation of the symmetric and antisymmetric branches in the isotropic V-notch eigenvalue problem. The small nonzero secondary coefficients may reflect numerical optimization or finite-geometry effects; they do not establish coupling between these local eigenbranches.

It is also observed that when the opening angle $\gamma$ exceeds approximately $100^\circ$, the singular exponent associated with the shear-dominant eigensolution approaches unity. 
This indicates that the corresponding stress singularity gradually vanishes, and the opening-dominant eigensolution remains the relevant singular field contribution in this regime.

\subsection{Identification of the characteristic angular functions}
\label{subsec:elastic_angular_reconstruction}

In this subsection, the data-driven approach introduced in Section~\ref{sec5.2} is used to identify the characteristic angular functions of the linear elastic notch-tip fields.
The considered field components are the displacements $u_r$ and $u_\theta$ and the stresses $\sigma_{rr}$, $\sigma_{\theta\theta}$, and $\sigma_{r\theta}$.
The field data are sampled along a circular arc at $r=10^{-4}a$.
The displacement and stress components are normalized separately using their respective reference values before the identification of the characteristic angular functions.

To examine the influence of the model complexity, different numbers of retained frequencies $N$ are considered. 
In the present study, $N=2$ and $N=3$ are tested for a notch-opening angle of $\gamma=45^\circ$. 
Both Mode-I and Mode-II angular functions are considered as representative examples.

The identified frequencies and corresponding amplitudes are summarized in Tables~\ref{tab:N2N3_modeI} and \ref{tab:N2N3_modeII}. 
Since the identified frequencies are shared by all field components within the same mode, they are listed only once for each retained frequency, while the amplitudes are reported separately for each component.

\begin{table}[pos=htbp]
	\centering
	\caption{Identified frequencies and amplitudes for the normalized Mode-I elastic notch-tip fields. Here, Comp. denotes the field component.}
	\label{tab:N2N3_modeI}
	\setlength{\tabcolsep}{3.5pt}
	\renewcommand{\arraystretch}{1.1}
	
	\begin{tabular}{cccc|cccc}
		\toprule
		\multicolumn{4}{c|}{(a) $N=2$} & \multicolumn{4}{c}{(b) $N=3$} \\
		\midrule
		Index & $k_i$ & Comp. & $(A_i,\;B_i)$
		& Index & $k_i$ & Comp. & $(A_i,\;B_i)$ \\
		\midrule
		
		\multirow{5}{*}{1} 
		& \multirow{5}{*}{0.495}
		& $u_r$ & $(0.000,\;1.889)$
		& \multirow{5}{*}{1} 
		& \multirow{5}{*}{0.495}
		& $u_r$ & $(0.000,\;1.890)$ \\
		
		& & $u_\theta$ & $(-3.100,\;0.000)$
		& & & $u_\theta$ & $(-3.101,\;0.000)$ \\
		
		& & $\sigma_{rr}$ & $(0.000,\;1.162)$
		& & & $\sigma_{rr}$ & $(0.000,\;1.162)$ \\
		
		& & $\sigma_{\theta\theta}$ & $(0.000,\;0.700)$
		& & & $\sigma_{\theta\theta}$ & $(0.000,\;0.700)$ \\
		
		& & $\sigma_{r\theta}$ & $(0.232,\;0.000)$
		& & & $\sigma_{r\theta}$ & $(0.231,\;0.000)$ \\
		\midrule
		
		\multirow{5}{*}{2} 
		& \multirow{5}{*}{1.508}
		& $u_r$ & $(0.000,\;-0.694)$
		& \multirow{5}{*}{2} 
		& \multirow{5}{*}{1.507}
		& $u_r$ & $(0.000,\;-0.695)$ \\
		
		& & $u_\theta$ & $(0.695,\;0.000)$
		& & & $u_\theta$ & $(0.696,\;0.000)$ \\
		
		& & $\sigma_{rr}$ & $(0.000,\;-0.268)$
		& & & $\sigma_{rr}$ & $(0.000,\;-0.269)$ \\
		
		& & $\sigma_{\theta\theta}$ & $(0.000,\;0.269)$
		& & & $\sigma_{\theta\theta}$ & $(0.000,\;0.269)$ \\
		
		& & $\sigma_{r\theta}$ & $(0.269,\;0.000)$
		& & & $\sigma_{r\theta}$ & $(0.269,\;0.000)$ \\
		
		\cmidrule(l){5-8}
		
		\multicolumn{4}{c|}{}
		& \multirow{5}{*}{3} 
		& \multirow{5}{*}{3.383}
		& $u_r$ & $(0.0,\;-5.6\times 10^{-4})$ \\
		
		\multicolumn{4}{c|}{}
		& & & $u_\theta$ & $(1.4\times 10^{-3},\;-1.0\times 10^{-5})$ \\
		
		\multicolumn{4}{c|}{}
		& & & $\sigma_{rr}$ & $(0.0,\;-1.1\times 10^{-4})$ \\
		
		\multicolumn{4}{c|}{}
		& & & $\sigma_{\theta\theta}$ & $(1.0\times 10^{-6},\;1.4\times 10^{-4})$ \\
		
		\multicolumn{4}{c|}{}
		& & & $\sigma_{r\theta}$ & $(2.9\times 10^{-4},\;0.0)$ \\
		\bottomrule
	\end{tabular}
\end{table}

\begin{table}[pos=htbp]
	\centering
	\caption{Identified frequencies and amplitudes for the normalized Mode-II elastic notch-tip fields. Here, Comp. denotes the field component.}
	\label{tab:N2N3_modeII}
	\setlength{\tabcolsep}{1.5pt}
	\renewcommand{\arraystretch}{1.1}
	
	\begin{tabular}{cccc|cccc}
		\toprule
		\multicolumn{4}{c|}{(a) $N=2$} & \multicolumn{4}{c}{(b) $N=3$} \\
		\midrule
		Index & $k_i$ & Comp. & $(A_i,\;B_i)$
		& Index & $k_i$ & Comp. & $(A_i,\;B_i)$ \\
		\midrule
		
		\multirow{5}{*}{1} 
		& \multirow{5}{*}{0.340}
		& $u_r$ & $(-1.662,\;1.0\times10^{-3})$
		& \multirow{5}{*}{1} 
		& \multirow{5}{*}{0.340}
		& $u_r$ & $(-1.662,\;9.8\times10^{-4})$ \\
		
		& & $u_\theta$ & $(-1.7\times10^{-3},\;-3.210)$
		& & & $u_\theta$ & $(-1.8\times10^{-3},\;-3.211)$ \\
		
		& & $\sigma_{rr}$ & $(-1.393,\;1.4\times10^{-4})$
		& & & $\sigma_{rr}$ & $(-1.392,\;1.4\times10^{-4})$ \\
		
		& & $\sigma_{\theta\theta}$ & $(-0.990,\;1.0\times10^{-5})$
		& & & $\sigma_{\theta\theta}$ & $(-0.988,\;1.2\times10^{-5})$ \\
		
		& & $\sigma_{r\theta}$ & $(-3.7\times10^{-5},\;0.202)$
		& & & $\sigma_{r\theta}$ & $(-5.3\times10^{-5},\;0.202)$ \\
		\midrule
		
		\multirow{5}{*}{2} 
		& \multirow{5}{*}{1.660}
		& $u_r$ & $(1.590,\;-6.2\times10^{-5})$
		& \multirow{5}{*}{2} 
		& \multirow{5}{*}{1.660}
		& $u_r$ & $(1.591,\;-9.8\times10^{-5})$ \\
		
		& & $u_\theta$ & $(4.8\times10^{-4},\;1.587)$
		& & & $u_\theta$ & $(5.7\times10^{-4},\;1.588)$ \\
		
		& & $\sigma_{rr}$ & $(0.803,\;1.0\times10^{-4})$
		& & & $\sigma_{rr}$ & $(0.804,\;1.0\times10^{-4})$ \\
		
		& & $\sigma_{\theta\theta}$ & $(-0.804,\;6.0\times10^{-6})$
		& & & $\sigma_{\theta\theta}$ & $(-0.804,\;1.1\times10^{-5})$ \\
		
		& & $\sigma_{r\theta}$ & $(3.1\times10^{-5},\;0.804)$
		& & & $\sigma_{r\theta}$ & $(4.5\times10^{-5},\;0.804)$ \\
		
		\cmidrule(l){5-8}
		
		\multicolumn{4}{c|}{}
		& \multirow{5}{*}{3} 
		& \multirow{5}{*}{3.488}
		& $u_r$ & $(2.2\times10^{-3},\;-5.6\times10^{-5})$ \\
		
		\multicolumn{4}{c|}{}
		& & & $u_\theta$ & $(2.5\times10^{-4},\;5.2\times10^{-4})$ \\
		
		\multicolumn{4}{c|}{}
		& & & $\sigma_{rr}$ & $(-2.8\times10^{-4},\;3.0\times10^{-6})$ \\
		
		\multicolumn{4}{c|}{}
		& & & $\sigma_{\theta\theta}$ & $(-3.7\times10^{-5},\;1.1\times10^{-5})$ \\
		
		\multicolumn{4}{c|}{}
		& & & $\sigma_{r\theta}$ & $(3.6\times10^{-5},\;-5.6\times10^{-5})$ \\
		\bottomrule
	\end{tabular}
\end{table}

For Mode-I with $N=2$, two dominant frequencies are obtained as
\begin{equation}
	k_1 \approx 0.495,\qquad k_2 \approx 1.508 .
\end{equation}
These values correspond to the characteristic angular terms $k_1=1-\lambda_{\mathrm{I}}$ and $k_2=1+\lambda_{\mathrm{I}}$, respectively, with $\lambda_{\mathrm{I}}\approx0.505$. 
When the number of retained frequencies is increased to $N=3$, the first two frequencies remain essentially unchanged, while an additional high-frequency term with $k_3\approx3.383$ appears. 
However, the associated amplitudes are several orders of magnitude smaller than those of the first two terms, indicating that the Mode-I angular functions are already well represented by the two dominant frequencies.

For Mode-II with $N=2$, the identified dominant frequencies are
\begin{equation}
	k_1 \approx 0.340,\qquad k_2 \approx 1.660 .
\end{equation}
These frequencies correspond to $k_1=1-\lambda_{\mathrm{II}}$ and $k_2=1+\lambda_{\mathrm{II}}$, respectively, with $\lambda_{\mathrm{II}}\approx0.660$. 
For $N=3$, the first two frequencies again remain stable, and the additional frequency $k_3\approx3.488$ has only very small amplitudes. 
This shows that the angular variation of the Mode-II fields is also governed primarily by the first two characteristic frequencies.

\begin{figure}[pos=htbp]
	\centering
	\includegraphics[scale=0.9]{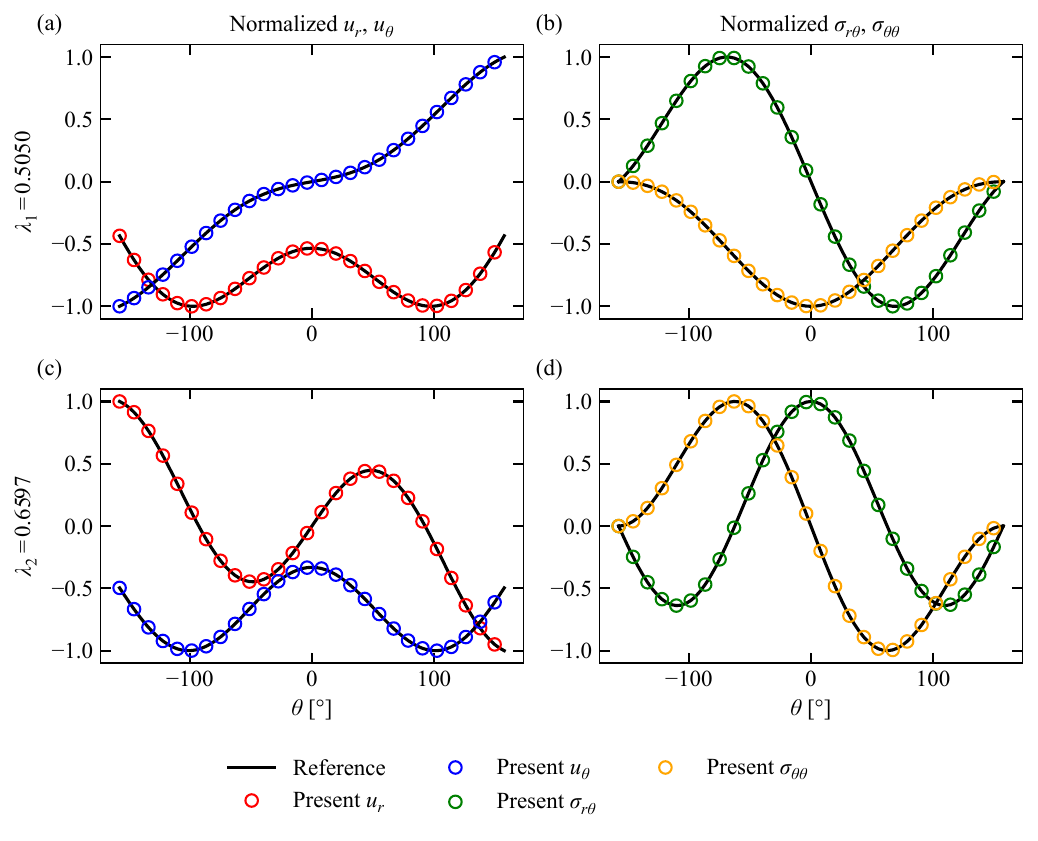}
	\caption{Identification of the characteristic angular functions for an
		elastic V-notch with $\gamma=45^\circ$:
		(a,b) Mode-I and (c,d) Mode-II.
		The identified angular functions are compared with reference functions
		calculated from the elastic V-notch formulation in
		Section~\ref{subsec:vnotch_elastic}.}
	\label{fig:CPT5_elastic_angular_function}
\end{figure}

These results are consistent with the classical elastic notch solution, in which the angular functions can be expressed as
\begin{equation}
	F(\theta)
	=
	a\sin[(1+\lambda)\theta]
	+
	b\cos[(1+\lambda)\theta]
	+
	c\sin[(1-\lambda)\theta]
	+
	d\cos[(1-\lambda)\theta],
\end{equation}
where $a$, $b$, $c$ and $d$ are constants. 
Therefore, for both Mode-I and Mode-II, the proposed data-driven procedure can successfully identify the dominant angular frequencies associated with the analytical expressions.

The reconstructed angular functions are compared with analytical references in Fig.~\ref{fig:CPT5_elastic_angular_function}. 
Figures~\ref{fig:CPT5_elastic_angular_function}(a) and (b) show the identified results for Mode-I, while Figs.~\ref{fig:CPT5_elastic_angular_function}(c) and (d) show those for Mode-II. 
Excellent agreement is obtained for the normalized displacement components $\widetilde{u}_r$ and $\widetilde{u}_\theta$, as well as for the normalized stress components $\widetilde{\sigma}_{\theta\theta}$ and $\widetilde{\sigma}_{r\theta}$.
Together with the frequency identification results, this confirms that the proposed data-driven approach can predict the angular variation of the singular stress field directly from the numerical solution of the proposed BBML framework, without knowledge of the analytical eigenfunctions.

\section{Numerical examples for linear piezoelectric notch analysis}

After the validation of the proposed BBML framework for purely elastic V-notch problems, the analysis is extended to piezoelectric V-notch problems. 
In piezoelectric materials, the mechanical and electric fields are coupled through the constitutive relations. 
Consequently, each singular eigensolution may contain both mechanical and electric field components, depending on the material properties, polarization direction, notch geometry, and electric boundary conditions. 
The resulting eigensolutions are coupled electroelastic modes.
The dependence of piezoelectric corner fields on material polarization and boundary conditions has also been examined in earlier asymptotic analyses~\cite{hwu2008electromechanical,yao2024piezoelectric_vnotches}.
The generalized piezoelectric fundamental solutions in the DBIE of Eq.~\eqref{eq:DBIE_piezo} are used for these examples~\cite{haojiang1998boundary}.

The proposed BBML framework is employed to identify the singular exponents of piezoelectric V-notches under amplitude-controlled electromechanical loading. 
The loading parameters are optimized to enhance the contribution of a target eigensolution while suppressing the contributions of the remaining eigensolutions. 
The singular exponents identified by the proposed BBML framework
are compared with the reference values obtained from the
electroelastic characteristic equation
\eqref{eq:piezo_vnotch_characteristic}.

\subsection{Problem description and loading configurations}

The applied mechanical tractions and physical electric displacement
are collected in the loading vector
\[
\boldsymbol{\ell}(\boldsymbol{\eta})
=
\begin{bmatrix}
	\sigma_{yy}\\
	D_y\\
	\tau_{xy}
\end{bmatrix}
=
\begin{bmatrix}
	\eta_1\sigma_0\\
	\eta_2D_0\\
	\eta_3\sigma_0
\end{bmatrix},
\]
where $\sigma_0$ and $D_0$ denote the reference mechanical stress and electric displacement, respectively. 
Their numerical values are both set to unity in the respective computational modeling. 
Accordingly, $\eta_1$, $\eta_2$ and $\eta_3$ are dimensionless coefficients specifying primarily the loading direction in the generalized electromechanical loading space.

Three modal-amplitude control configurations are considered:
\begin{itemize}
	\item \textbf{Case 1: Normal-traction reference loading configuration}
	\[
	\eta_1=1,
	\qquad
	(\eta_2,\eta_3)\in(-1,1).
	\]
	
	\item \textbf{Case 2: Electric-displacement reference loading configuration}
	\[
	\eta_2=1,
	\qquad
	(\eta_1,\eta_3)\in(-1,1).
	\]
	
	\item \textbf{Case 3: Shear-traction reference loading configuration}
	\[
	\eta_3=1,
	\qquad
	(\eta_1,\eta_2)\in(-1,1).
	\]
\end{itemize}

In each loading configuration, the coefficient fixed to unity defines the primary normalized loading component, while the other two coefficients represent trainable secondary loading contributions. 
The bounds $|\eta_i|<1$ ensure that the fixed component has the largest amplitude in the normalized loading space. 
These bounds are enforced numerically through a smooth bounded parameterization.

Because the considered piezoelectric problem is linear, changing the overall loading magnitude only scales the field response and modal amplitudes but does not affect the singular exponents. 
The loading optimization therefore controls only the relative excitation of the admissible eigensolutions and facilitates their numerical identification.

The piezoelectric eigenvalue spectrum is examined for opening angles $\gamma=0^\circ,15^\circ,\ldots,165^\circ$. The zero-angle case is the crack limit and is distinguished from finite-opening-angle V-notches when interpreting the results.
The three loading configurations are used to selectively excite and identify the relevant singular branches over the considered range of notch-angles.

Unless otherwise specified, the numerical settings are identical to those employed for the elastic V-notch examples. 
The NNs use the \textit{Tanh} activation function and have three hidden layers of 20 neurons each. Numerical integration uses 32 Gaussian points, and training is performed for 50{,}000 epochs. Based on the elastic sensitivity analysis, the GNTNN region extends over 10\% of the notch length.

Two piezoelectric materials, PZT-4 Type 1 and PZT-5H, are considered. 
Their material properties are summarized in Table~\ref{tab:piezo_constants}. Unless otherwise specified, the polarization direction is fixed as $\beta=0^\circ$.

\begin{table}[pos=htbp]
	\centering
	\caption{Material constants used for PZT-4 Type~1 and PZT-5H~\cite{rodriguez2019crack}. Elastic constants $c_{ij}$ are in $10^{9}\,\mathrm{N/m^2}$, piezoelectric constants $e_{ij}$ in $\mathrm{C/m^2}$, and dielectric constants $\kappa_{ij}$ in $10^{-9}\,\mathrm{F/m}$.}
	\label{tab:piezo_constants}
	\renewcommand{\arraystretch}{1.15}
	\begin{tabular}{lcc}
		\toprule
		Parameter & PZT-4 Type~1 & PZT-5H \\
		\midrule
		$c_{11}$ & 139 & 126 \\
		$c_{13}$ & 74.3 & 84.1 \\
		$c_{33}$ & 113 & 117 \\
		$c_{44}$ & 25.6 & 23.0 \\
		$e_{31}$ & $-6.98$ & $-6.50$ \\
		$e_{33}$ & 13.84 & 23.30 \\
		$e_{15}$ & 13.44 & 17.44 \\
		$\kappa_{11}$ & 6.00 & 15.03 \\
		$\kappa_{33}$ & 5.47 & 13.00 \\
		\bottomrule
	\end{tabular}
\end{table}

\subsection{Identification of the singular exponents}

\begin{figure}[pos=htbp]
	\centering
	\includegraphics[scale=0.9]{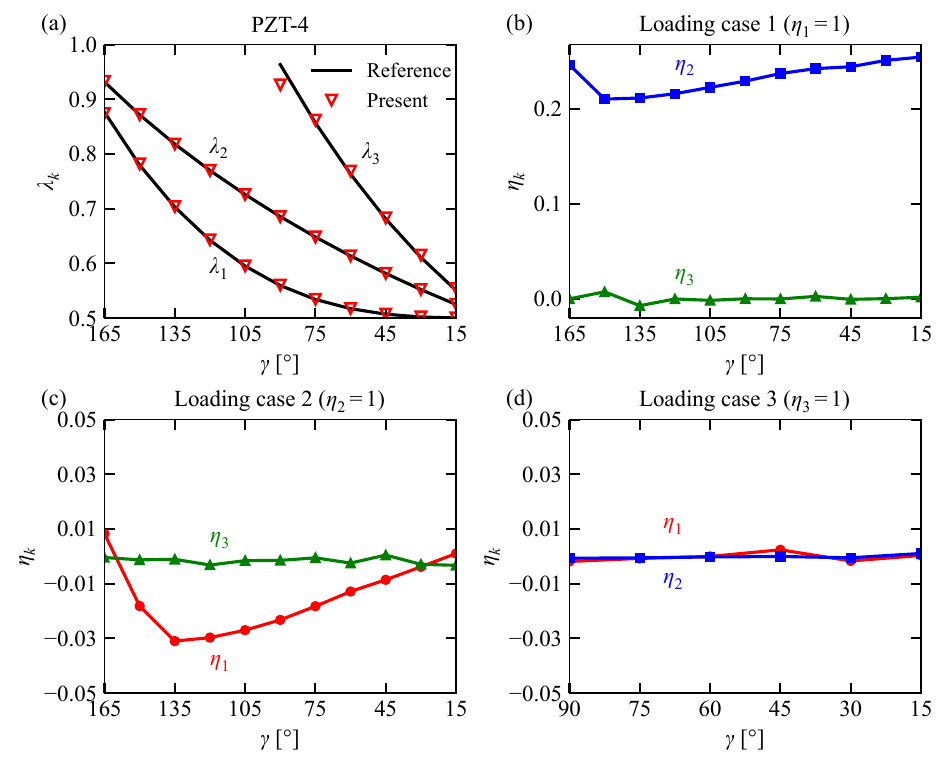}
	\caption{Singular exponents and optimized loading coefficients for PZT-4 as functions of the notch-opening angle $\gamma$ for $\beta=0^\circ$:
		(a) BBML-identified singular exponents $\lambda_1$, $\lambda_2$ and $\lambda_3$ compared with reference values obtained by numerically solving Eq.~\eqref{eq:piezo_vnotch_characteristic},
		(b) $\eta_2$ and $\eta_3$ for loading Case~1 with $\eta_1=1$,
		(c) $\eta_1$ and $\eta_3$ for loading Case~2 with $\eta_2=1$,
		and (d) $\eta_1$ and $\eta_2$ for loading Case~3 with $\eta_3=1$.}
	\label{fig:CPT5_Alpha_PZT4}
\end{figure}

\begin{figure}[pos=htbp]
	\centering
	\includegraphics[scale=0.9]{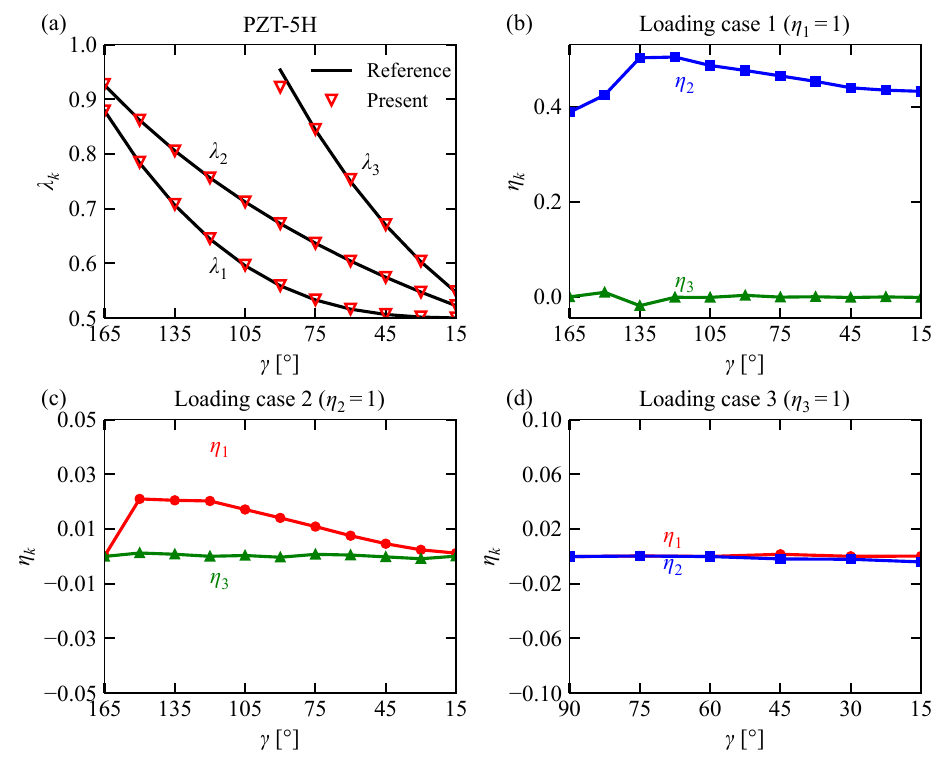}
	\caption{Singular exponents and optimized loading coefficients for PZT-5H as functions of the notch-opening angle $\gamma$ for $\beta=0^\circ$:
		(a) BBML-identified singular exponents $\lambda_1$, $\lambda_2$ and $\lambda_3$ compared with reference values obtained by numerically solving Eq.~\eqref{eq:piezo_vnotch_characteristic},
		(b) $\eta_2$ and $\eta_3$ for loading Case~1 with $\eta_1=1$,
		(c) $\eta_1$ and $\eta_3$ for loading Case~2 with $\eta_2=1$,
		and (d) $\eta_1$ and $\eta_2$ for loading Case~3 with $\eta_3=1$.}
	\label{fig:CPT5_Alpha_PZT5H}
\end{figure}

In this subsection, the singular behavior of piezoelectric V-notches is analyzed with the polarization direction fixed as $\beta=0^\circ$.
Figures~\ref{fig:CPT5_Alpha_PZT4} and~\ref{fig:CPT5_Alpha_PZT5H} present the identified singular exponents and the corresponding optimized loading coefficients for PZT-4 and PZT-5H, respectively.
The three eigenexponents, denoted by $\lambda_1$, $\lambda_2$, and $\lambda_3$, are identified using loading Cases~1--3. An exponent below unity produces a singular stress and electric-displacement field.
As shown in Figs.~\ref{fig:CPT5_Alpha_PZT4}(a) and~\ref{fig:CPT5_Alpha_PZT5H}(a), the numerical results agree well with the analytical solutions, confirming the accuracy of the proposed BBML framework.

The optimized loading coefficients describe relative loading amplitudes in the normalized electromechanical loading space.
Their absolute values depend on the normalization of the loading components and should therefore not be interpreted as direct measures of electromechanical coupling.
In the following discussion, the coefficients are used to indicate which additional loading components are required to obtain a finite-domain response dominated by a selected eigensolution.

\textbullet\ \textbf{Case 1: Normal-traction reference loading configuration}

Under the normal-traction reference loading configuration, the singular exponent $\lambda_1$ is consistently identified.
The optimized coefficients show that a finite electric displacement component is generally required, whereas the shear loading coefficient $\eta_3$ remains close to zero.

\begin{figure}[pos=htbp]
	\centering
	\includegraphics[scale=0.9]{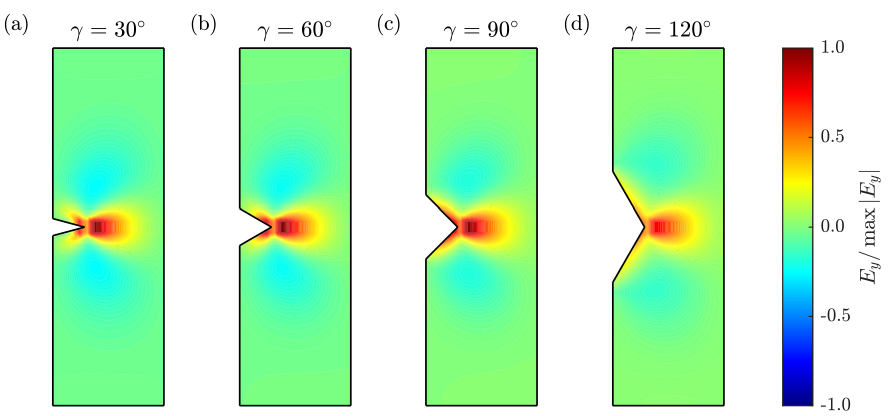}
	\caption{Normalized electric field component $\overline{E}_y=E_y/\max|E_y|$ for PZT-5H under the normal-traction reference loading configuration for different notch-opening angles:
		(a) $\gamma=30^\circ$,
		(b) $\gamma=60^\circ$,
		(c) $\gamma=90^\circ$, and
		(d) $\gamma=120^\circ$.}
	\label{fig:CPT5_case_1_Ey}
\end{figure}

A representative feature of this loading configuration is that the normalized electric field component $\overline{E}_y$ along the upper and lower boundaries remains approximately zero, as shown in Fig.~\ref{fig:CPT5_case_1_Ey}.
Accordingly, the potential variation in the vertical direction near these boundaries is small.

According to the piezoelectric constitutive relations, the electric displacement contains contributions from both the mechanical strains and the electric field.
The condition $\overline{E}_y\approx0$ indicates that, along the considered boundaries, the prescribed electric displacement is mainly balanced by the piezoelectric contribution associated with the mechanical deformation, while the contribution associated with $E_y$ is small.
Thus, the optimized electric displacement component is compatible with a mechanically induced polarization response under the present loading configuration.

This observation applies only to the considered outer boundaries.
In the vicinity of the notch-tip, non-zero and strongly varying electric fields may still develop because of the local electroelastic field concentration.
Therefore, the nearly vanishing value of $\overline{E}_y$ along the outer boundaries does not imply that the electric field vanishes throughout the domain.

The optimized shear loading coefficient $\eta_3$ remains close to zero for both PZT-4 and PZT-5H.
This indicates that no significant additional shear loading is required to obtain a response dominated by the eigensolution associated with $\lambda_1$ for $\beta=0^\circ$.

\begin{figure}[pos=htbp]
	\centering
	\includegraphics[scale=0.9]{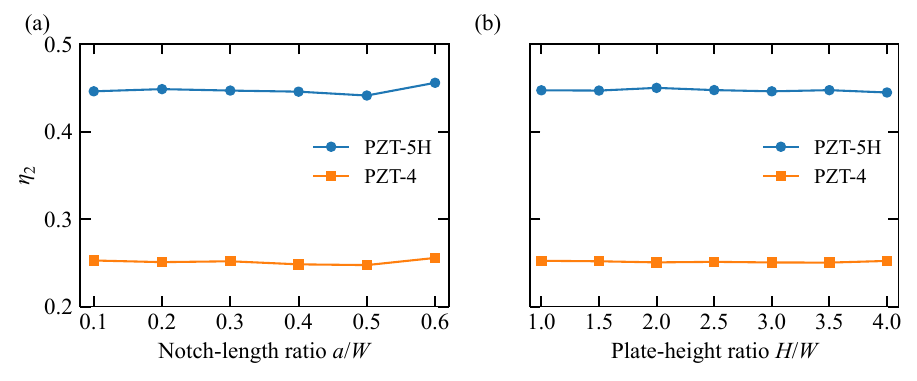}
	\caption{Influence of the finite plate geometry on the optimized electric-displacement coefficient $\eta_2$ for loading Case~1 and $\beta=0^\circ$:
		(a) Variation with the notch-length ratio $a/W$, and
		(b) variation with the plate-height ratio $H/W$.}
	\label{fig:CPT5_CL_Sizes_Piezo}
\end{figure}

Since the optimized electric-displacement coefficient $\eta_2$ has a finite value in loading Case~1, an additional study is performed to examine its dependence on the finite plate geometry.
Figure~\ref{fig:CPT5_CL_Sizes_Piezo} shows the optimized value of $\eta_2$ for different notch-length ratios $a/W$ and plate-height ratios $H/W$.
Only small variations are observed over the considered ranges, indicating that the optimized relative loading coefficient is nearly unchanged for different finite plate geometries.
During the internal monitoring of the training process, the identified singular exponent $\lambda_1$ remains in excellent agreement with the analytical solution for all considered geometries.
The slight variations in $\eta_2$ may therefore be attributed mainly to the finite-domain response and the sensitivity of the NNs optimization.

\textbullet\ \textbf{Case 2: Electric displacement reference loading configuration}

\begin{figure}[pos=htbp]
	\centering
	\includegraphics[scale=0.9]{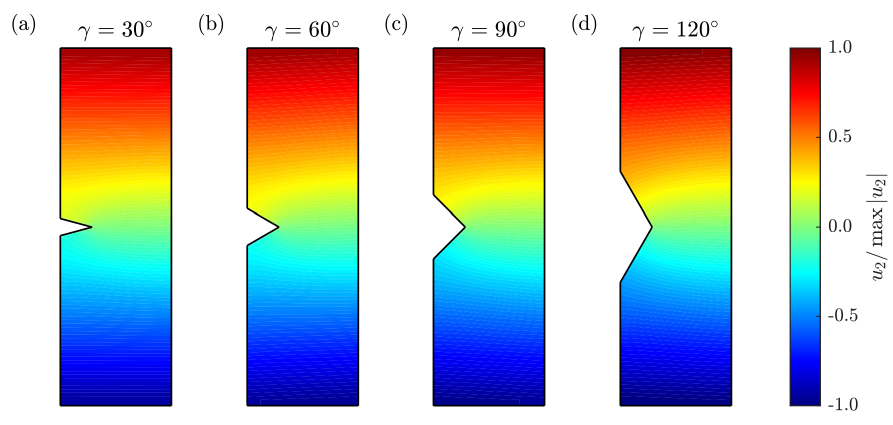}
	\caption{Normalized vertical displacement field $\overline{u}_2=u_2/\max|u_2|$ for PZT-5H under the electric-displacement reference loading configuration for different notch-opening angles:
		(a) $\gamma=30^\circ$,
		(b) $\gamma=60^\circ$,
		(c) $\gamma=90^\circ$, and
		(d) $\gamma=120^\circ$.}
	\label{fig:CPT5_case_2_u2}
\end{figure}

Under the electric-displacement reference loading configuration, the loading coefficient $\eta_2$ is fixed to unity and the singular branch $\lambda_2$ is identified.
Although the electric displacement is used as the reference loading component, the resulting normalized vertical displacement field $\overline{u}_2$ is non-zero, as shown in Fig.~\ref{fig:CPT5_case_2_u2}.
The displacement field exhibits an opening deformation pattern near the notch-tip.
This demonstrates the coupled nature of the corresponding eigensolution and shows that it should not be interpreted as a purely electric mode.

The mechanical deformation accompanying the electric loading is a consequence of the converse piezoelectric effect.
However, the observed mechanical and electric fields are components of the same coupled electroelastic eigensolution rather than separate mechanical and electric modes.

\textbullet\ \textbf{Case 3: Shear-traction reference loading configuration}

Under the shear-traction reference loading configuration, the singular exponent $\lambda_3$ is identified.
For $\beta=0^\circ$, both optimized secondary coefficients, $\eta_1$ and $\eta_2$, remain close to zero.
This indicates that the corresponding eigensolution can be obtained as the dominant contribution in the finite-domain response without significant additional normal-traction or electric-displacement loading.

\begin{figure}[pos=htbp]
	\centering
	\includegraphics[scale=0.9]{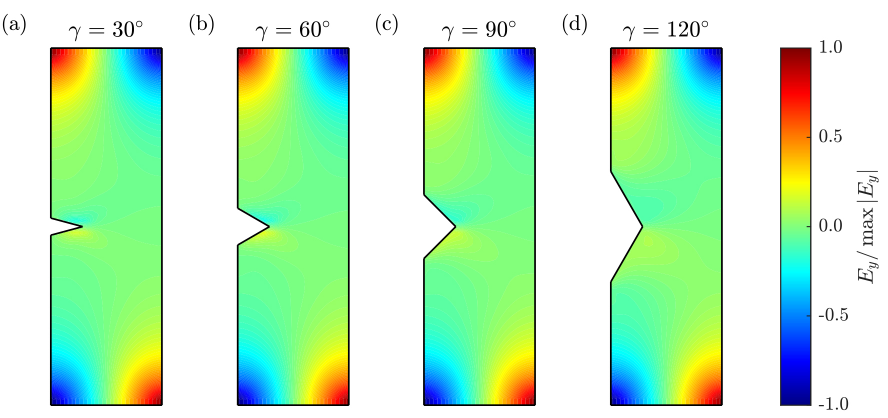}
	\caption{Normalized electric-field component $\overline{E}_y=E_y/\max|E_y|$ for PZT-5H under the shear-traction reference loading configuration for different notch-opening angles:
		(a) $\gamma=30^\circ$,
		(b) $\gamma=60^\circ$,
		(c) $\gamma=90^\circ$, and
		(d) $\gamma=120^\circ$.}
	\label{fig:CPT5_case_3_Ey}
\end{figure}

The corresponding normalized electric-field component $\overline{E}_y$ is shown in Fig.~\ref{fig:CPT5_case_3_Ey}.
For all considered notch-opening angles, the field exhibits a smooth variation between the upper and lower boundaries.

The exponent $\lambda_3$ increases with the notch-opening angle, and the associated singularity progressively weakens as $\lambda_3$ approaches unity.
Since the corresponding stress and electric-displacement fields behave as $r^{\lambda_3-1}$, their near-tip amplification decreases as $\lambda_3$ approaches unity.
When $\lambda_3\geq1$, this eigensolution no longer produces singular stress or electric-displacement fields, although it remains part of the local eigenvalue spectrum.

At $\gamma=165^\circ$, the relatively large value of $\lambda_3$ corresponds to a weak near-tip singularity.
Consequently, the loss function is less sensitive to variations in $\lambda_3$, which may account for the observed deviation of the identified value from the analytical solution.

The above results are obtained for the polarization direction $\beta=0^\circ$.
When the polarization direction changes, the transformed material coefficients modify the mechanical and electric components of the coupled eigensolutions.
The effect of the polarization direction is discussed later.

\subsubsection{Stability and invariance of loading coefficients}

To assess the reliability and physical meaning of the identified loading coefficients, a series of validation studies are conducted to examine their stability and scaling invariance.
Unlike the singular exponents, which are intrinsic properties of the local asymptotic eigenvalue problem and admit analytical reference solutions, the loading coefficients are not unique physical invariants.
Instead, they mainly describe effective directions in the electromechanical loading space that control the modal amplitudes and allow individual eigensolutions to become dominant in the finite-domain response.
Their validity is therefore assessed through consistency, robustness, and physical interpretability.

\paragraph{Stability under initialization}

The robustness of the identified loading coefficients is examined by performing multiple training runs with different initial values of the trainable variables and different random seeds.
Case~1 is taken as a representative example, and the notch-opening angle is fixed as $\gamma=45^\circ$.
For the adopted normalization and loading parameterization, the converged value of the secondary loading coefficient is $\eta_2=0.443$.

\begin{figure}[pos=htbp]
	\centering
	\includegraphics[scale=0.75]{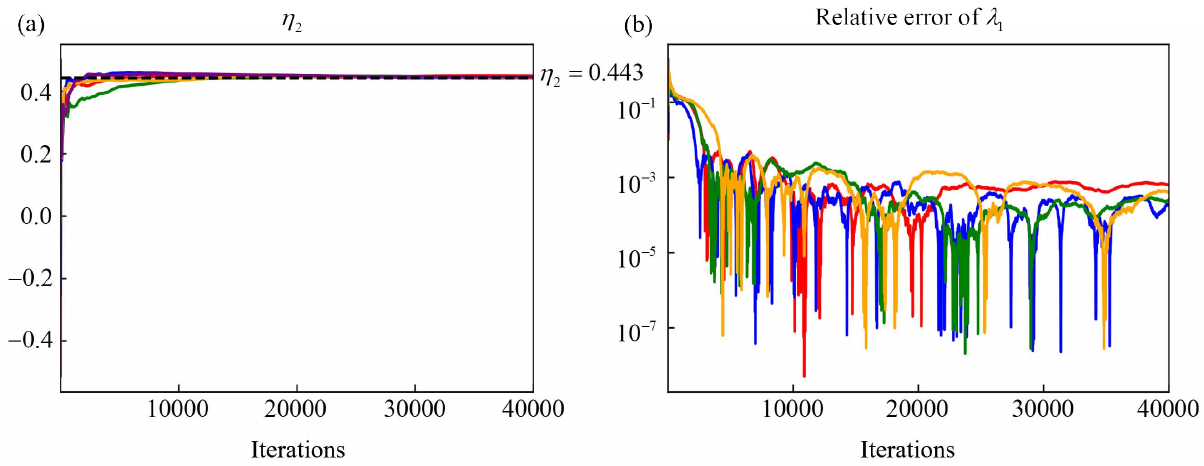}
	\caption{Stability and scaling analysis for the
		normal-traction-referenced loading configuration with
		$\gamma=45^\circ$:
		(a) convergence of the optimized loading coefficient
		$\eta_2$ from five initial values,
		$\eta_2^{(0)}=-0.5,-0.25,0,0.25$, and $0.5$,
		toward $\eta_2=0.443$;
		(b) relative error of the identified singular exponent
		$\lambda_1$ when the applied loading is scaled by factors
		of $-10$, $-5$, $5$, and $10$.
		The curves in each panel are identified in the corresponding
		legend.}
	\label{fig:CPT5_stability}
\end{figure}

As shown in Fig.~\ref{fig:CPT5_stability}(a), the optimized coefficient $\eta_2$ converges to the same value from different initializations.
Although the early-stage trajectories depend on the initial values, all runs eventually approach $\eta_2\approx0.443$.
This indicates that the coefficient is stable across the tested initializations.

The coefficient $\eta_3$ remains close to zero in all runs, with only negligible variation.
For this case, the results support a loading combination dominated by normal traction and electric displacement, with a negligible shear-traction component.

\paragraph{Invariance under loading scaling}

To examine the invariance of the identified singular exponent with respect to the overall loading magnitude, different scaling factors are applied to the prescribed loading vector.
Case~1 with $\gamma=45^\circ$ is again considered.
Because the electroelastic problem is linear, multiplying all loading components by a common nonzero factor preserves their ratios and the local eigenexponents. A negative factor reverses the overall sign of the loading and field response.

Figure~\ref{fig:CPT5_stability}(b) shows the relative error of the identified singular exponent $\lambda_1$ under different loading scales.
For all cases, the relative error decreases rapidly during training and remains small after convergence.
These results are consistent with the invariance of the identified exponent under overall loading scaling, including reversal of the loading sign.
The loading coefficients should therefore be interpreted as defining a direction in the electromechanical loading space rather than an absolute loading magnitude.

\subsection{Effect of the polarization direction}

\begin{figure}[pos=htbp]
	\centering
	\includegraphics[scale=0.9]{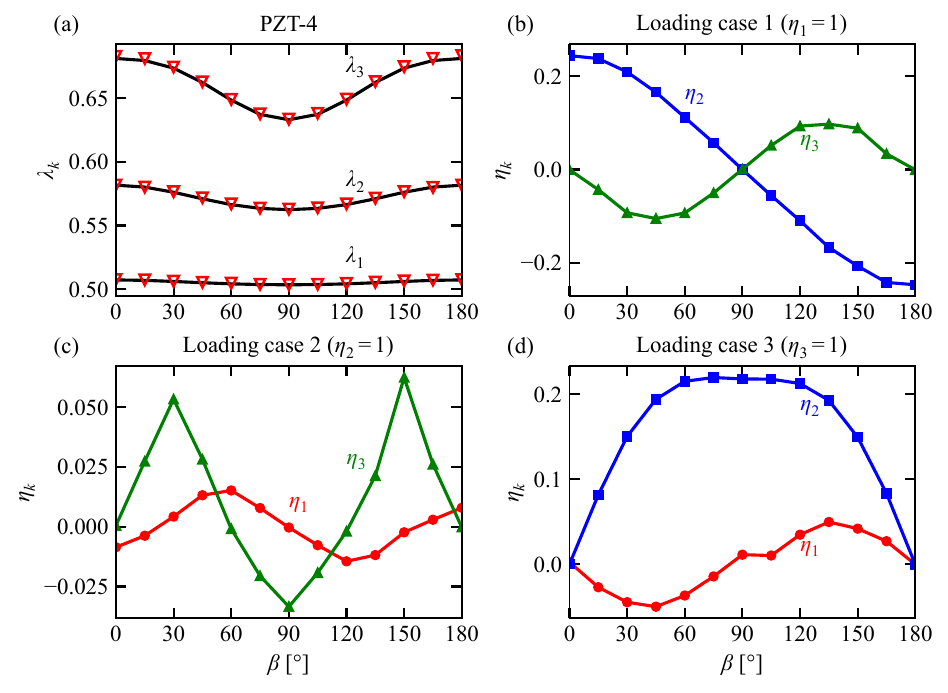}
	\caption{Singular exponents and optimized loading coefficients for PZT-4 as functions of the polarization angle $\beta$:
		(a) calculated singular exponents $\lambda_1$, $\lambda_2$ and $\lambda_3$ compared with reference values obtained by numerically solving Eq.~\eqref{eq:piezo_vnotch_characteristic},
		(b) $\eta_2$ and $\eta_3$ for loading Case~1 with $\eta_1=1$,
		(c) $\eta_1$ and $\eta_3$ for loading Case~2 with $\eta_2=1$,
		and (d) $\eta_1$ and $\eta_2$ for loading Case~3 with $\eta_3=1$.}
	\label{fig:CPT5_Pol_PZT4}
\end{figure}

\begin{figure}[pos=htbp]
	\centering
	\includegraphics[scale=0.9]{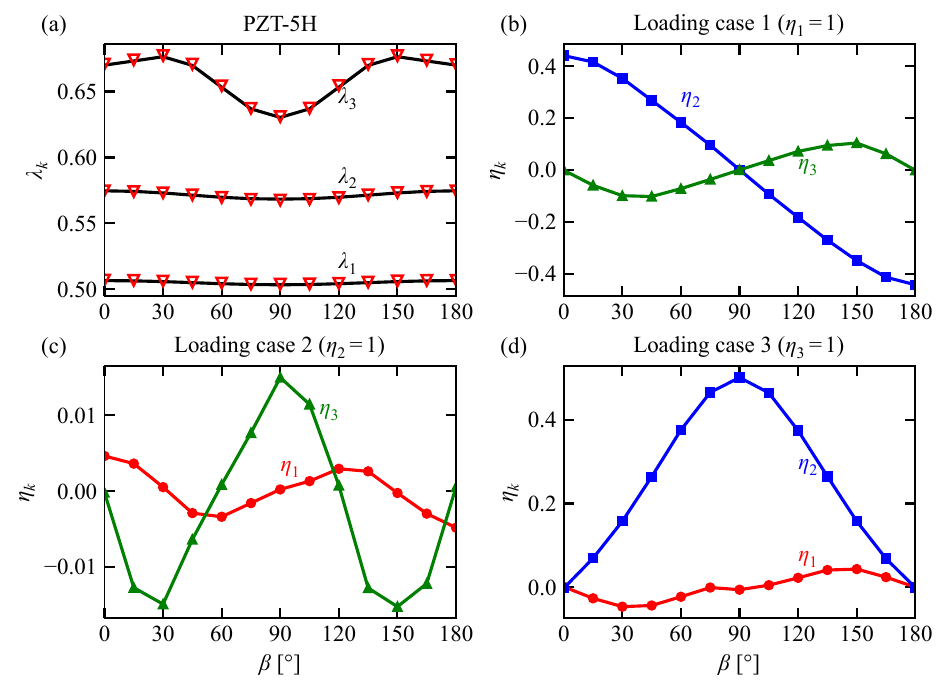}
	\caption{Singular exponents and optimized loading coefficients for PZT-5H as functions of the polarization angle $\beta$:
		(a) calculated singular exponents $\lambda_1$, $\lambda_2$, and $\lambda_3$ compared with reference values obtained by numerically solving Eq.~\eqref{eq:piezo_vnotch_characteristic};
		(b) $\eta_2$ and $\eta_3$ for loading Case~1 with $\eta_1=1$;
		(c) $\eta_1$ and $\eta_3$ for loading Case~2 with $\eta_2=1$;
		and (d) $\eta_1$ and $\eta_2$ for loading Case~3 with $\eta_3=1$.}
	\label{fig:CPT5_Pol_PZT5}
\end{figure}

As shown in Figs.~\ref{fig:CPT5_Pol_PZT4}(a) and~\ref{fig:CPT5_Pol_PZT5}(a), the identified singular exponents of both PZT-4 and PZT-5H vary moderately with the polarization direction $\beta$ and closely follow the corresponding analytical solutions.
Although the two materials exhibit different quantitative variations because of their different electromechanical properties, the proposed method maintains good identification accuracy over the considered polarization range.

The optimized loading coefficients for PZT-4 and PZT-5H also exhibit the same overall qualitative behavior, although their magnitudes differ.
To avoid repetitive discussion, the influence of the polarization direction on the optimized loading coefficients is analyzed below primarily for PZT-4 as a representative example, while the corresponding PZT-5H results are provided in Fig.~\ref{fig:CPT5_Pol_PZT5} for comparison.
For the adopted loading parameterization, these coefficients describe combinations that preferentially excite the selected eigensolutions in the finite plate.

\textbullet\ \textbf{Case 1: Normal-traction reference loading configuration}

Figures~\ref{fig:CPT5_Pol_PZT4}(b) and~\ref{fig:CPT5_Pol_PZT5}(b) present the results for loading Case~1, in which the normal traction component is fixed as the reference loading component.
When $\beta=0^\circ$, the optimized electric-displacement loading coefficient $\eta_2$ has a relatively large magnitude, whereas the shear-traction loading coefficient $\eta_3$ remains close to zero.
Thus, the optimized loading for this configuration combines normal traction and electric displacement, with a negligible additional shear-traction component.

This behavior is consistent with the piezoelectric constitutive relations.
For $\beta=0^\circ$, normal mechanical deformation can induce a normal electric displacement through the piezoelectric effect.
Therefore, the optimized electric displacement component is consistent with the piezoelectric polarization associated with the normal mechanical deformation.
This loading coefficient characterizes the selected finite-domain response; it does not represent an independent electric eigenmode.

As the polarization direction deviates from the principal material axis, the projection of the piezoelectric coupling onto the global loading components changes.
Consequently, the optimized electric-displacement loading coefficient varies continuously with $\beta$ and changes sign after $\beta=90^\circ$.
The shear-traction loading coefficient remains relatively small over the considered range, indicating that no significant additional shear-traction loading is required for this eigensolution.
PZT-4 and PZT-5H exhibit the same qualitative behavior, although the magnitudes of their optimized loading coefficients differ because of their different electromechanical properties.

\textbullet\ \textbf{Case 2: Electric-displacement reference loading configuration}

Figures~\ref{fig:CPT5_Pol_PZT4}(c) and~\ref{fig:CPT5_Pol_PZT5}(c) present the results for loading Case~2, in which the electric displacement component is fixed as the reference loading component.
For both materials, the optimized secondary coefficients $\eta_1$ and $\eta_3$ remain considerably smaller than the fixed coefficient $\eta_2=1$.
This indicates that the corresponding eigensolution is primarily associated with the electric-displacement loading, while only relatively small normal- and shear-traction components are required because of the electromechanical coupling.

The coefficients in both materials show approximately symmetric or antisymmetric trends about $\beta=90^\circ$: $\eta_1$ changes sign between mirrored orientations, such as $45^\circ$ and $135^\circ$, whereas $\eta_3$ has similar values at those orientations. These trends describe the computed loading coefficients for the present geometry and loading conventions.

Small deviations from these trends occur, particularly where a secondary coefficient approaches zero. The plotted values alone do not establish whether these deviations arise from optimization variability or from the finite-domain loading configuration.

\textbullet\ \textbf{Case 3: Shear-traction reference loading configuration}

Figures~\ref{fig:CPT5_Pol_PZT4}(d) and~\ref{fig:CPT5_Pol_PZT5}(d) present the results for loading Case~3, in which the shear traction component is fixed as the reference loading component.
When $\beta=0^\circ$ or $\beta=180^\circ$, both secondary coefficients are close to zero.
Under these polarization directions, a response dominated by the corresponding eigensolution can therefore be obtained primarily using the shear-traction loading component.

For intermediate polarization directions, rotation of the material axes couples the global shear stress, normal stress, and electric field components.
Consequently, the optimized electric-displacement loading coefficient becomes non-zero, while the normal-traction loading coefficient remains relatively small.
In the optimized combinations, the electric-displacement contribution depends on the polarization angle, while shear traction remains the reference loading component.

The coefficients again show approximate symmetry-related trends about $\beta=90^\circ$.
The electric-displacement loading coefficient $\eta_2$ is approximately symmetric, such that mirrored polarization directions, for example $\beta=45^\circ$ and $135^\circ$, produce similar values.
By contrast, the normal-traction loading coefficient $\eta_1$ follows an approximately antisymmetric trend, with similar magnitudes and opposite signs at mirrored polarization directions.
The same qualitative behavior is observed for PZT-4 and PZT-5H.

The computed $\eta_1$ values approach zero at several angles, where small changes are particularly visible on the plotted scale. The observed trends should not be interpreted as exact symmetry identities without an accompanying analysis of the complete geometry and boundary conditions.

Overall, the results for both PZT-4 and PZT-5H demonstrate that the polarization direction has a pronounced influence on the loading combinations required to obtain piezoelectric responses dominated by the individual eigensolutions, whereas the singular exponents vary only moderately over the considered range.
The coefficients also display approximate symmetry-related trends between mirrored polarization orientations for the cases examined.

\subsection{Identification of the characteristic angular functions}
\label{subsec:piezo_angular_reconstruction}

Analogous to the elastic case, the same data-driven learning strategy is applied to reconstruct the characteristic angular functions of piezoelectric V-notch fields.
However, the interpretation of the reconstructed representation differs from that for isotropic elastic V-notches.
In the elastic case, the dominant angular frequencies can be directly related to the analytical terms $(1\pm\lambda)\theta$.
The proposed framework therefore not only reconstructs the angular functions, but also recovers the dominant angular frequencies associated with the analytical representation.

\begin{figure}[pos=htbp]
	\centering
	\includegraphics[scale=0.9]{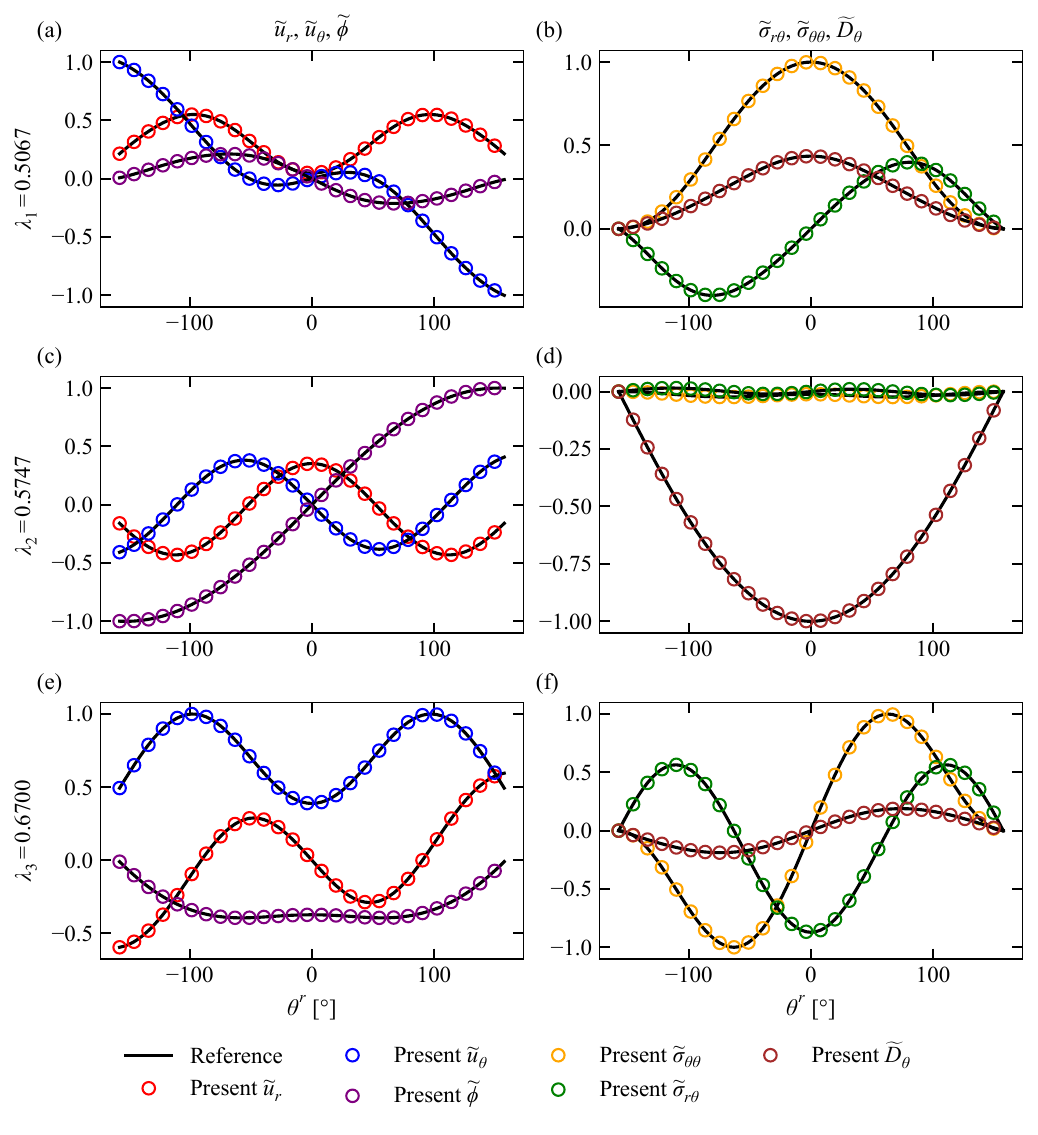}
	\caption{Reconstruction of the characteristic angular functions for a piezoelectric V-notch:
		(a,b) eigensolution 1,
		(c,d) eigensolution 2, and
		(e,f) eigensolution 3.
		The reconstructed angular functions are compared with the corresponding
		reference solutions for the normalized displacement, electric potential,
		stress, and electric displacement components, as described in
		Section~\ref{subsec:vnotch_piezo}.}
	\label{fig:CPT5_piezo_angular_function}
\end{figure}

The analytical structure of the piezoelectric eigensolutions is
derived in Section~\ref{subsec:vnotch_piezo}.
As shown in Eq.~\eqref{eq:piezo_vnotch_explicit_fields},
the angular dependence of the stress and electric displacement
components of the $k$th eigensolution contains terms of the form~\cite{xu2000singularities}
\begin{equation}
	\chi_n^{\lambda_k-1}(\theta^r),
	\qquad
	\chi_n(\theta^r)
	=
	\cos\theta^r+\mu_n\sin\theta^r,
	\qquad n=1,\ldots,6,
\end{equation}
where $\mu_n$ are the material characteristic roots.
The coefficients $c_n^{(k)}$ follow from the null vector of
the boundary matrix in Eq.~\eqref{eq:piezo_vnotch_eigenproblem}.
The corresponding displacement and electric-potential angular
functions follow from the complex-potential representation and
constitutive relations summarized in Section~\ref{subsec:vnotch_piezo}.

For piezoelectric V-notches, the angular functions are determined by a coupled electroelastic eigenvalue problem and depend on the material roots and the associated eigenvectors.
In general, they cannot be reduced to a simple set of trigonometric terms involving only $(1\pm\lambda)\theta$.
The retained trigonometric terms in the present data-driven model should therefore be interpreted as an effective approximation basis rather than as directly identifiable analytical frequencies.
The adequacy of this approximation for the cases examined is assessed against the reference angular functions below.

The reconstructed angular functions are compared with the reference solutions in Fig.~\ref{fig:CPT5_piezo_angular_function}.
Excellent agreement is obtained for the normalized displacement components $\widetilde{u}_r$ and $\widetilde{u}_\theta$, the normalized electric potential $\widetilde{\phi}$, the normalized stress components $\widetilde{\sigma}_{\theta\theta}$ and $\widetilde{\sigma}_{r\theta}$, and the normalized electric displacement component $\widetilde{D}_\theta$.
For these examples, the agreement shows that the fitted basis reproduces the sampled angular dependence of the coupled fields without prescribing analytical eigenfunctions in the regression.

\section{Conclusions}

This study extends the BBML framework to the identification of near-tip eigenfields in elastic and piezoelectric V-notches. GNTNNs represent the radial power-law terms with trainable exponents, while adjustable boundary loading coefficients are used to obtain responses dominated by selected eigensolutions. After exponent identification, characteristic angular functions are reconstructed from computed interior fields without prescribing their analytical forms during training.

For isotropic elastic notches, the identified exponents agree closely with the roots of the Williams characteristic equations over the opening angles examined. The sensitivity studies show that a GNTNN region extending over 10\% of the notch length gives small identification errors in the considered plate, while the theoretical exponents remain independent of the outer plate dimensions. The reconstructed angular functions reproduce the dominant frequencies of the analytical elastic solution.

For PZT-4 and PZT-5H, the identified electroelastic exponents agree with reference solutions over the tested notch angles and polarization directions. Optimization within a loading space containing normal traction, electric displacement, and shear traction yields loading combinations that preferentially excite different coupled eigensolutions. The optimized coefficients depend on the loading normalization and finite-domain configuration; they should be interpreted as mode-selective loading parameters, not intrinsic measures of electromechanical coupling. The reconstructed angular functions also agree with the reference displacement, potential, stress, and electric-displacement fields in the cases examined. For these piezoelectric fields, the fitted trigonometric basis is a numerical approximation to the angular dependence rather than an analytical eigenfunction expansion.

The results establish a boundary-based route for identifying dominant radial exponents and reconstructing angular fields in the elastic and piezoelectric V-notch problems considered here. Extending the approach to other coupled materials or more complex interfaces will require suitable boundary integral kernels and a loading space that can sufficiently separate the target modes.

\appendix
\numberwithin{equation}{section}
\section{Fundamental solutions for isotropic linear elasticity}
\label{app:elastic_dbie_fundamental}

For the plane-strain elastic examples, the displacement and traction
fundamental solutions are~\cite{zhang2026novel}
\begin{align}
	u_{ij}^{\ast}(\mathbf{x},\boldsymbol{\xi})
	&=
	\frac{1}{8\pi\mu_{\mathrm{el}}(1-\nu)}
	\left[(4\nu-3)\ln r\,\delta_{ij}+r_{,i}r_{,j}\right],
	\label{eq:app_elastic_U}
	\\
	t_{ij}^{\ast}(\mathbf{x},\boldsymbol{\xi})
	&=
	-\frac{1}{4\pi(1-\nu)r}
	\left\{
	\frac{\partial r}{\partial n}
	\left[(1-2\nu)\delta_{ij}+2r_{,i}r_{,j}\right]
	-(1-2\nu)\left(r_{,i}n_j-r_{,j}n_i\right)
	\right\},
	\label{eq:app_elastic_T}
\end{align}
where $i,j=1,2$, $\mu_{\mathrm{el}}$ is the shear modulus,
$\nu$ is Poisson's ratio, and $\delta_{ij}$ is the Kronecker delta.
The collocation point is $\boldsymbol{\xi}$, the integration point
is $\mathbf{x}$, and
$r=\lVert\mathbf{x}-\boldsymbol{\xi}\rVert$,
$r_{,i}=(x_i-\xi_i)/r$, and
$\partial r/\partial n=r_{,k}n_k(\mathbf{x})$.
Here $\mathbf n(\mathbf{x})$ is the outward unit normal at the
integration point, consistently with the piezoelectric kernels below.

\section{Fundamental solutions for transversely isotropic piezoelectric materials}
\label{app:piezo_dbie_fundamental}

For a transversely isotropic piezoelectric material polarized
along the $x_2$-axis under plane-strain conditions in the
$x_1$--$x_2$ plane, the fundamental solutions can be expressed
in the following explicit form~\cite{haojiang1998boundary,gu2021electroelastic,zhang2024boundary}.
For $\beta\ne0^\circ$, the material-axis kernels and the associated tractions must be transformed consistently with the global coordinates and boundary normals used in the polarization study.
The electric entries are interpreted with the convention
$u_3=-\phi$ and $t_3=D_n=-\omega$ from
Eq.~\eqref{eq:generalized_up_piezo}.
As in Ding et al., the third columns of the displacement and traction
kernels contain the physical fundamental potential and surface charge,
respectively: $u_{I3}^{\ast}=\phi_I^{\ast}$ and
$t_{I3}^{\ast}=\omega_I^{\ast}=-D_i^{\ast(I)}n_i$.

Consistent with Section~\ref{subsec:BIE_piezo},
$\mathbf{x}=(x_1,x_2)$ denotes the field point and
$\boldsymbol{\xi}=(\xi_1,\xi_2)$ denotes the source point.
Define
\begin{equation}
	\widehat{x}=x_1-\xi_1,
	\qquad
	\widehat{y}_m=s_m(x_2-\xi_2),
	\qquad
	r_m^2=\widehat{x}^{\,2}+\widehat{y}_m^{\,2},
	\qquad m=1,2,3.
	\label{eq:app_ti_piezo_coordinates}
\end{equation}

The displacement fundamental solutions are
\begin{align}
	u_{11}^{\ast}
	&=
	\sum_{m=1}^{3} A_m\ln r_m,
	\label{eq:app_ti_piezo_U11}
	\\
	u_{12}^{\ast}
	&=
	\sum_{m=1}^{3}
	\alpha_{m1}A_m
	\arctan\left(
	\frac{\widehat{x}}{\widehat{y}_m}
	\right),
	\label{eq:app_ti_piezo_U12}
	\\
	u_{13}^{\ast}
	&=
	\sum_{m=1}^{3}
	\alpha_{m2}A_m
	\arctan\left(
	\frac{\widehat{x}}{\widehat{y}_m}
	\right),
	\label{eq:app_ti_piezo_U13}
	\\
	u_{21}^{\ast}
	&=
	-\sum_{m=1}^{3}
	B_m
	\arctan\left(
	\frac{\widehat{x}}{\widehat{y}_m}
	\right),
	\label{eq:app_ti_piezo_U21}
	\\
	u_{22}^{\ast}
	&=
	\sum_{m=1}^{3}
	\alpha_{m1}B_m\ln r_m,
	\label{eq:app_ti_piezo_U22}
	\\
	u_{23}^{\ast}
	&=
	\sum_{m=1}^{3}
	\alpha_{m2}B_m\ln r_m,
	\label{eq:app_ti_piezo_U23}
	\\
	u_{31}^{\ast}
	&=
	-\sum_{m=1}^{3}
	C_m
	\arctan\left(
	\frac{\widehat{x}}{\widehat{y}_m}
	\right),
	\label{eq:app_ti_piezo_U31}
	\\
	u_{32}^{\ast}
	&=
	\sum_{m=1}^{3}
	\alpha_{m1}C_m\ln r_m,
	\label{eq:app_ti_piezo_U32}
	\\
	u_{33}^{\ast}
	&=
	\sum_{m=1}^{3}
	\alpha_{m2}C_m\ln r_m.
	\label{eq:app_ti_piezo_U33}
\end{align}

The corresponding traction fundamental solutions are
\begin{align}
	t_{11}^{\ast}
	&=
	n_1(\mathbf{x})
	\sum_{m=1}^{3}
	k_{11}^{m}A_m
	\frac{\widehat{x}}{r_m^2}
	+
	n_2(\mathbf{x})
	\sum_{m=1}^{3}
	k_{14}^{m}A_m
	\frac{\widehat{y}_m}{r_m^2},
	\label{eq:app_ti_piezo_T11}
	\\
	t_{12}^{\ast}
	&=
	n_1(\mathbf{x})
	\sum_{m=1}^{3}
	k_{14}^{m}A_m
	\frac{\widehat{y}_m}{r_m^2}
	+
	n_2(\mathbf{x})
	\sum_{m=1}^{3}
	k_{12}^{m}A_m
	\frac{\widehat{x}}{r_m^2},
	\label{eq:app_ti_piezo_T12}
	\\
	t_{13}^{\ast}
	&=
	-n_1(\mathbf{x})
	\sum_{m=1}^{3}
	k_{15}^{m}A_m
	\frac{\widehat{y}_m}{r_m^2}
	-
	n_2(\mathbf{x})
	\sum_{m=1}^{3}
	k_{13}^{m}A_m
	\frac{\widehat{x}}{r_m^2},
	\label{eq:app_ti_piezo_T13}
	\\
	t_{21}^{\ast}
	&=
	n_1(\mathbf{x})
	\sum_{m=1}^{3}
	k_{21}^{m}B_m
	\frac{\widehat{y}_m}{r_m^2}
	+
	n_2(\mathbf{x})
	\sum_{m=1}^{3}
	k_{24}^{m}B_m
	\frac{\widehat{x}}{r_m^2},
	\label{eq:app_ti_piezo_T21}
	\\
	t_{22}^{\ast}
	&=
	n_1(\mathbf{x})
	\sum_{m=1}^{3}
	k_{24}^{m}B_m
	\frac{\widehat{x}}{r_m^2}
	+
	n_2(\mathbf{x})
	\sum_{m=1}^{3}
	k_{22}^{m}B_m
	\frac{\widehat{y}_m}{r_m^2},
	\label{eq:app_ti_piezo_T22}
	\\
	t_{23}^{\ast}
	&=
	-n_1(\mathbf{x})
	\sum_{m=1}^{3}
	k_{25}^{m}B_m
	\frac{\widehat{x}}{r_m^2}
	-
	n_2(\mathbf{x})
	\sum_{m=1}^{3}
	k_{23}^{m}B_m
	\frac{\widehat{y}_m}{r_m^2},
	\label{eq:app_ti_piezo_T23}
	\\
	t_{31}^{\ast}
	&=
	n_1(\mathbf{x})
	\sum_{m=1}^{3}
	k_{21}^{m}C_m
	\frac{\widehat{y}_m}{r_m^2}
	+
	n_2(\mathbf{x})
	\sum_{m=1}^{3}
	k_{24}^{m}C_m
	\frac{\widehat{x}}{r_m^2},
	\label{eq:app_ti_piezo_T31}
	\\
	t_{32}^{\ast}
	&=
	n_1(\mathbf{x})
	\sum_{m=1}^{3}
	k_{24}^{m}C_m
	\frac{\widehat{x}}{r_m^2}
	+
	n_2(\mathbf{x})
	\sum_{m=1}^{3}
	k_{22}^{m}C_m
	\frac{\widehat{y}_m}{r_m^2},
	\label{eq:app_ti_piezo_T32}
	\\
	t_{33}^{\ast}
	&=
	-n_1(\mathbf{x})
	\sum_{m=1}^{3}
	k_{25}^{m}C_m
	\frac{\widehat{x}}{r_m^2}
	-
	n_2(\mathbf{x})
	\sum_{m=1}^{3}
	k_{23}^{m}C_m
	\frac{\widehat{y}_m}{r_m^2}.
	\label{eq:app_ti_piezo_T33}
\end{align}

Here, the arguments $(\mathbf{x},\boldsymbol{\xi})$ of
$u_{IJ}^{\ast}$ and $t_{IJ}^{\ast}$ have been omitted for
brevity, and $\mathbf{n}(\mathbf{x})$ denotes the outward
unit normal at the field point.
The parameters $s_m$, $\alpha_{m1}$, $\alpha_{m2}$,
$A_m$, $B_m$, $C_m$, and $k_{aj}^{m}$
($m=1,2,3$, $a=1,2$, $j=1,\ldots,5$)
are determined by the elastic, piezoelectric, and dielectric
constants.
Their definitions and detailed derivation can be found
in Ding et al.~\cite{haojiang1998boundary}.

\clearpage
\begingroup
\renewcommand{\bibfont}{\fontsize{8pt}{9pt}\selectfont}
\setlength{\bibsep}{0pt}
\bibliographystyle{elsarticle-num}
\bibliography{references_cmame}
\endgroup
\end{document}